\documentclass[aps,prb,twocolumn,superscriptaddress,longbibliography,floatfix]{revtex4-2}
\usepackage{amsmath,amssymb,bm,graphicx,hyperref,xcolor}
\hypersetup{hidelinks}
\newcommand{\vq}{\mathbf q}\newcommand{\vQ}{\mathbf Q}
\providecommand{\vr}{}\renewcommand{\vr}{\mathbf r}
\newcommand{\nfl}{n_{\rm FL}}
\newcommand{\nb}{n_{b}}
\begin{document}

\title{Luttinger's theorem and bipolaron phase separation in the adiabatic Holstein model}
\author{Matheus de Sousa}
\email{msousa@sjtu.edu.cn}
\affiliation{School of Physics and Astronomy, Shanghai Jiao Tong University, Shanghai 200240, China}\begin{abstract}
When strong electron--phonon coupling binds some of the electrons into bipolarons, the remaining electrons may form a Fermi surface enclosing fewer states than the electron density. We ask what structure such a state requires and which structure the Holstein model selects. A spin-resolved version of Oshikawa's flux-insertion argument shows that the momentum not carried by the small Fermi sea must be carried by additional low-energy structure: symmetry breaking, topological order, or extra gapless excitations. Solving the static-phonon (Born--Oppenheimer) problem of the two-dimensional Holstein model at low density, we find that the lowest state among those tested is phase separation between a Fermi liquid and an insulating bipolaron crystal or dense droplet, with Luttinger's count satisfied in each phase. For one phonon dispersion, the coexistence boundaries follow in closed form and, through a particle--hole identity, coincide with those of a recently proposed mixed state. At phonon frequency $\omega_0=0.1t$ and in the upper part of the coexistence window, defect motion in the bipolaron crystal is more than five orders of magnitude slower than the competing energy differences, so we predict the same outcome there.
\end{abstract}
\maketitle

\section{Introduction}\label{sec:intro}
Migdal--Eliashberg theory rests on the smallness of vertex corrections in the adiabatic ratio $\omega_0/E_F$~\cite{Migdal1958,Eliashberg1960}. Strong electron--phonon coupling has long been known to produce small polarons and bipolarons~\cite{Holstein1959,LangFirsov1963,AlexandrovMott1995,Micnas1990}, and the theory fails once they form~\cite{Esterlis2018,Esterlis2019,ChubukovAbanovEsterlisKivelson2020}. Near the onset of bipolaron formation, only some of the electrons may bind. A natural picture is then a two-fluid state in which a Fermi liquid (FL) of density $\nfl<n$, whose Fermi surface encloses fewer states than the electron density $n$, coexists with localized bipolarons. Whether such a state can be a homogeneous metal, or what additional structure it requires, is a basic question about strongly coupled electron--phonon systems. Variational treatments of the two- and three-dimensional Holstein model find such an intermediate ``mixed state'' between the Migdal--Eliashberg metal and the bipolaron insulator, and its small Fermi surface has been discussed in analogy with the fractionalized Fermi liquid (FL$^*$)~\cite{Prokofev2026,Chubukov2026PRB,SSV2003,SVS2004,Sachdev2026}.

Luttinger's theorem~\cite{Luttinger1960,LuttingerWard1960} has a non-perturbative, topological proof due to Oshikawa~\cite{Oshikawa2000}, which extends the one-dimensional argument of Ref.~\cite{YamanakaOshikawaAffleck1997} and is closely related to the Lieb--Schultz--Mattis (LSM) theorem~\cite{LSM1961,Oshikawa2000b,Hastings2004}. Because the proof uses only charge conservation and lattice translations, together with an assumption about the low-energy spectrum, a Fermi surface of the ``wrong'' volume cannot occur without additional low-energy structure, such as spontaneous symmetry breaking, topological order, or gapless excitations beyond the Fermi sea~\cite{SSV2003,ParamekantiVishwanath2004,ElseThorngrenSenthil2021}. In this paper, we first determine the structure that a state with a small Fermi surface must have, and we then identify the state that the Holstein model selects.

The adiabatic limit of the Holstein model has been studied before~\cite{MillisMuellerShraiman1996,Alexandrov2001}. Esterlis, Kivelson, and Scalapino~\cite{Esterlis2019} treated the phonons classically with next-nearest-neighbor hopping $t'=-0.3t$ and $\mu$ set so that $n=0.8$ at $T=0.25t$, and found a lattice gas of hard-core bipolarons. Their $T=0$ mean-field calculation, restricted to uniform and $\vQ=(\pi,\pi)$ states, gives a first-order transition into a $(\pi,\pi)$ charge-density wave (CDW), so that at fixed density the system would phase separate into an $n=1$ region and a region with $n<0.8$. Classical-phonon studies of spinless fermions likewise find coexistence between an FL and a charge-ordered insulator rather than a homogeneous distorted metal~\cite{Sekhar2004,Bhattacharyya2020}, and a classical-phonon study of the spinful three-dimensional model reports a tendency toward phase separation at low density~\cite{Murthy2023}. For static bipolarons, the problem is related to the Falicov--Kimball model, in which heavy and light particles are proven to segregate in one dimension~\cite{Lemberger1992} and, for large enough repulsion, in any dimension away from half filling~\cite{FreericksLiebUeltschi2002,FreericksLiebUeltschi2002PRL}. Doping a checkerboard solid of mobile hard-core bosons also leads to phase separation~\cite{BatrouniScalettar2000,Hebert2001}. Determinant quantum Monte Carlo (DQMC) has shown that Migdal--Eliashberg theory fails once bipolarons form~\cite{Esterlis2018}, with short-range charge correlations even at low filling~\cite{Nosarzewski2021}, CDW order near half filling~\cite{HohenadlerBatrouni2019,Bradley2021}, and signatures of first-order behavior in $n(\mu)$~\cite{Bradley2021,Neuhaus2026}. The Luttinger count in polaronic states has been examined with Luttinger--Ward integrals~\cite{AbanovChubukov2026} and dynamical mean-field theory~\cite{Koller2005}, and the theorem itself has been recast as a winding number of the Green's function~\cite{SekiYunoki2017}. None of these approaches uses the flux argument, which does not require a specific Green's function.

Our main results are as follows. First, a flux quantum coupled to one spin species shows that in any state with a conventional Fermi sea of volume $\nfl/2$ per spin, a momentum $2\pi\nb L_y$ with $\nb=(n-\nfl)/2$ must be carried by low-energy degrees of freedom beyond the Fermi sea, associated with a broken symmetry, with topological order, or with further gapless modes (Sec.~\ref{sec:flux}). Second, in the static limit, broken translation symmetry is the only option available, and at low density ($n\le0.5$), the static configurations of lowest energy that we find separate into an FL and either a dilute insulating bipolaron crystal or a dense droplet (Secs.~\ref{sec:adiabatic} and~\ref{sec:bo}). Third, for one phonon dispersion, a particle--hole identity yields the coexistence boundaries in closed form. These boundaries match those of a recently proposed variational mixed state~\cite{Prokofev2026,Chubukov2026PRB}, but the coexisting dense phase is a compressible, nearly filled band (Secs.~\ref{sec:bo} and~\ref{sec:discussion}). Fourth, at $\omega_0=0.1t$ and $K\gtrsim2.8t$, bipolaron defects move too slowly to change this outcome (Sec.~\ref{sec:tunneling}). Appendix~\ref{app:bo} gives numerical details.

\section{Model and symmetries}\label{sec:model}
We consider
\begin{multline}
H=-t\!\sum_{\langle ij\rangle\sigma}\!(c^\dagger_{i\sigma}c_{j\sigma}+{\rm h.c.})+g\sum_iX_in_i\\
+\sum_\vq\Big[\frac{P_\vq P_{-\vq}}2+\frac{\omega_0(\vq)^2}2X_\vq X_{-\vq}\Big],
\label{eq:H}
\end{multline}
on the square lattice, with $n_i=\sum_\sigma c^\dagger_{i\sigma}c_{i\sigma}$. With $X=(b+b^\dagger)/\sqrt{2\omega_0}$, the coupling is $\frac{g}{\sqrt{2\omega_0}}\rho_\vq(b_\vq+b^\dagger_{-\vq})$, with $\rho_\vq$ the Fourier transform of $n_i$, the form used in Refs.~\cite{Prokofev2026,Chubukov2026PRB}. We define $K(\vq)=g^2/\omega_0(\vq)^2$ and $K_0\equiv K(\vq=0)=g^2/\omega_0^2$. Unless stated otherwise, we consider the Einstein phonon, $\omega_0(\vq)=\omega_0$, for which $K(\vq)$ is a constant that we write as $K$. The dimensionless coupling is $\lambda_0=N_F(n)K$, with $N_F$ the free density of states per spin per site. In the atomic limit, $E(n_i)=-Kn_i^2/2$, so a bipolaron binds with $U_{\rm eff}=-K$, an energy $-K$ per electron. Because the phonons are neutral, $H$ conserves $N_\uparrow$ and $N_\downarrow$ separately, and it is translation invariant.

\begin{figure*}
\includegraphics[width=\textwidth]{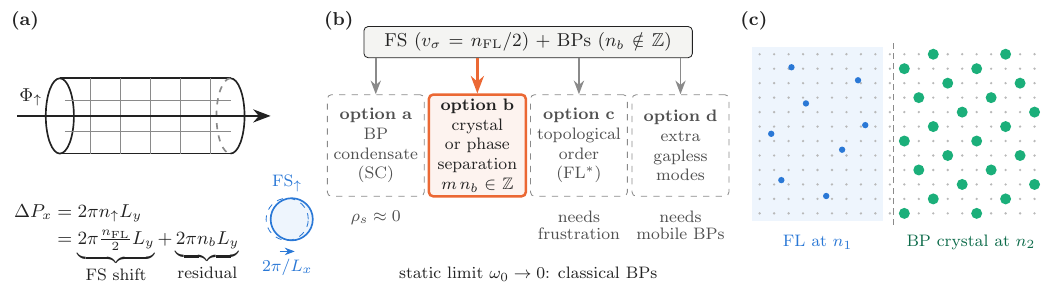}
\caption{Flux insertion for a Fermi liquid coexisting with bipolarons (BPs). (a)~Threading $2\pi$ flux coupled only to up-spin electrons shifts the momentum by $2\pi n_\uparrow L_y$. A Fermi sea (FS) with $v_\sigma=\nfl/2$ accounts for only part of it and leaves $2\pi\nb L_y$. (b)~The four outcomes for $\nb\notin\mathbb Z$ when the remainder forms a BP sector (Sec.~\ref{sec:flux}). The static-phonon Holstein model realizes option~(b). (c)~Sketch of the lowest Born--Oppenheimer state, a Fermi liquid (FL) at $n_1$ coexisting with a $\sqrt5\times\sqrt5$ BP crystal at $n_2$.}
\label{fig:schematic}
\end{figure*}
\section{Flux insertion and the bipolaron deficit}\label{sec:flux}

\paragraph{Spin-resolved flux insertion.}
We place the system on an $L_x\times L_y$ torus and thread a flux $\Phi$ through the hole that couples to the up-spin electrons only, i.e., we multiply every $x$-directed up-spin hopping by $e^{i\Phi/L_x}$. The resulting $H(\Phi)$ commutes with $N_\uparrow$, $N_\downarrow$, $T_x$ and $T_y$, and the phonon terms do not depend on $\Phi$. The large gauge transformation
\begin{equation}
U_\uparrow=\exp\Big(-\frac{2\pi i}{L_x}\sum_\vr x\,n_{\vr\uparrow}\Big)
\end{equation}
maps $H(2\pi)$ to $H(0)$. It removes the Peierls phase on every bond, including the boundary bond, and commutes with $X_\vr$, $P_\vr$ and $n_\vr$, so the Holstein coupling is untouched. Because $n_{\vr\uparrow}\in\{0,1\}$, one finds $T_xU_\uparrow T_x^{-1}=U_\uparrow e^{-2\pi iN_\uparrow/L_x}$, so adiabatically threading $2\pi$ flux into a ground state of momentum $P_x^0$ and applying $U_\uparrow$ gives a low-energy eigenstate of $H(0)$ with
\begin{equation}
P_x'=P_x^0-2\pi\,n_\uparrow L_y\pmod{2\pi},\qquad n_\uparrow=N_\uparrow/L_xL_y .
\label{eq:dP}
\end{equation}

This is Oshikawa's argument~\cite{Oshikawa2000b,Oshikawa2000} with the phonons as spectators. It uses only locality, the two conserved charges, and translation invariance, and the infinite on-site phonon Hilbert space plays no role, just as for lattice bosons~\cite{Oshikawa2000b}. We resolve spin because a singlet bipolaron carries one unit of $\uparrow$-charge and therefore sees the $\uparrow$-flux as a $2\pi$ flux. With the charge flux, a bipolaron would see $4\pi$, and the constraint would be weaker by a factor of two. Figure~\ref{fig:schematic} summarizes the argument and its outcome.

\paragraph{Fermi-sea accounting and the residual momentum.}
If the only low-energy excitations are Landau quasiparticles of a Fermi sea with $v_\sigma$ states per site and spin, the flux shifts the up Fermi sea rigidly by $2\pi/L_x$. This excitation carries momentum $2\pi v_\uparrow L_y$, and comparison with Eq.~\eqref{eq:dP} gives Luttinger's theorem $v_\sigma=n_\sigma\pmod1$ for any electron--phonon coupling and any $\omega_0/E_F$.

Now suppose instead that the state contains a conventional up-spin quasiparticle Fermi sea of volume $v_\uparrow=\nfl/2<n_\uparrow$. Subtracting its rigid boost from Eq.~\eqref{eq:dP} leaves the residual momentum
\begin{equation}
\Delta P^{\rm res}_x=2\pi\Big(n_\uparrow-\frac{\nfl}2\Big)L_y\equiv2\pi\,\nb L_y\pmod{2\pi},
\label{eq:deficit}
\end{equation}
with $\nb=(n-\nfl)/2$. Equation~\eqref{eq:deficit} must be carried by low-energy degrees of freedom that the assumed Fermi sea does not account for. For $\nb\notin\mathbb Z$, at $T=0$ and with $U(1)_\uparrow\times U(1)_\downarrow$ and translations unbroken by the Hamiltonian, the state must therefore have additional low-energy structure: degenerate ground states from spontaneous symmetry breaking, a topological ground-state degeneracy, or gapless excitations beyond the Fermi sea. The argument does not specify these degrees of freedom. In particular, Eq.~\eqref{eq:H} conserves only $N_\uparrow$ and $N_\downarrow$, not the number of bipolarons, which can convert into pairs of electrons, so Eq.~\eqref{eq:deficit} is not a separate LSM theorem for bipolarons.

\paragraph{Two-fluid interpretation.}
A natural reading of a small Fermi surface near bipolaron formation is a two-fluid state, a Fermi sea with $v_\sigma=\nfl/2$ coexisting with singlet bipolarons of density $\nb$~\cite{SachdevYang2006}. If, in addition, the bipolarons form a distinct low-energy sector in which conversion into electrons is irrelevant at low energies, Eq.~\eqref{eq:deficit} becomes the LSM constraint for charge-$2e$ bosons at filling $\nb$ per unit cell~\cite{Oshikawa2000b}, and the standard LSM consequences~\cite{Oshikawa2000b,Hastings2005} apply to that sector. Under this hypothesis, a state with a Fermi sea of volume $\nfl/2$ per spin and $\nb\notin\mathbb Z$ realizes one of the following.
\begin{enumerate}
\renewcommand{\labelenumi}{(\alph{enumi})}\setlength{\itemsep}{0pt}
\item \emph{Bipolaron condensation} (superconductivity). Conversion processes $b^\dagger_ic_{i\downarrow}c_{i\uparrow}$ then gap the FL by proximity.
\item \emph{Translation-symmetry breaking} (bipolaron crystal, CDW, or phase separation). With an $m$-site unit cell, a gapped bipolaron sector requires $m\nb\in\mathbb Z$, and the FL obeys Luttinger's theorem in the folded zone~\cite{Altshuler1998}. Macroscopic phase separation is the limit $m\to\infty$, in which each domain satisfies Luttinger's theorem with its local density.
\item \emph{Topological order} (a gapped bipolaron sector with topologically degenerate ground states). Threading $2\pi$ $\uparrow$-flux inserts an anyon through the hole and connects degenerate states whose momenta differ by Eq.~\eqref{eq:deficit}.
\item \emph{Additional gapless degrees of freedom} (a gapless bipolaron sector that is none of (a)--(c)). A separately identifiable Bose metal is one example, but the constraint does not require it.
\end{enumerate}

Option (c) is a bosonic analog of FL$^*$~\cite{SSV2003,SVS2004,ParamekantiVishwanath2004} whose topological sector is built from charged singlets rather than neutral local moments. For $\nb=p/q$ in lowest terms, the flux must connect the ground state to a degenerate state whose momentum differs by $2\pi pL_y/q$, which, for $L_y$ coprime to $q$, requires at least $q$ topologically distinct sectors on the torus~\cite{OshikawaSenthil2006}. Its fingerprints are the absence of Bragg peaks, short-ranged pair correlations, a gap in the bipolaron sector, and zero entropy as $T\to0$, while the itinerant fermions keep the system compressible~\cite{SSV2003,SVS2004}.

Options (a), (c), and (d) all require bipolaron kinetic energy. In the static limit $\omega_0\to0$, bipolaron motion is absent and only (b) remains. Sections~\ref{sec:adiabatic} and~\ref{sec:bo} show how the Born--Oppenheimer energetics realize (b), and Sec.~\ref{sec:tunneling} asks to what extent this continues to small nonzero $\omega_0$.

\section{Static limit and the Falicov--Kimball lattice gas}\label{sec:adiabatic}
\paragraph{Born--Oppenheimer functional.}
We now turn to the adiabatic regime, $\omega_0\ll t$. For $\omega_0\to0$ at fixed $K$, the phonons are static, and for frozen $\{X_i\}$, the electrons are free in the potential $gX_i$. Minimizing over $X$ (Hellmann--Feynman), we obtain $X_\vq=-g n_\vq/\omega_0(\vq)^2$, where $n_\vq=\langle\rho_\vq\rangle$ is the Fourier transform of the mean site density. The Born--Oppenheimer ground state is therefore the lowest unrestricted density-channel Hartree solution of
\begin{equation}
E_{\rm BO}[\gamma]={\rm Tr}\,h_0\gamma-\frac12\sum_{ij}n_iK_{ij}n_j ,
\label{eq:EBO}
\end{equation}
with $\gamma$ the one-body density matrix of a Slater determinant, $n_i$ its spin-summed diagonal, $h_0$ the hopping matrix and $K_{ij}$ the Fourier transform of $K(\vq)$. Equation~\eqref{eq:EBO} is the exact $\omega_0\to0$ limit of the ground-state energy. Quantum corrections are $O(\omega_0)$ (zero point) plus exponentially small tunneling terms. The uniform solution reproduces the FL energy $e_{\rm FL}=e_{\rm kin}(n)-Kn^2/2$, with $e_{\rm kin}(n)$ the kinetic energy per site of free electrons at density $n$, and the atomic bipolaron has energy $-K$ per electron. These two ingredients define the simplest two-fluid variational energy~\cite{Prokofev2026}, and Eq.~\eqref{eq:EBO} also contains the $O(t^2/K)$ corrections to it. We refer to the global minimum of Eq.~\eqref{eq:EBO} as the Born--Oppenheimer solution.

\paragraph{\texorpdfstring{Bipolaron energetics to $O(t^2/K)$.}{Bipolaron energetics to O(t2/K).}}
An isolated bipolaron sits in a well of depth $2K$, and virtual hopping lowers its bound level to $\varepsilon_b=-2K-zt^2/(2K)$ ($z=4$). Adding the elastic energy $2K$ of the distortion to the energy $2\varepsilon_b$ of the two electrons gives
\begin{equation}
E_{BP}=-2K-\frac{4t^2}{K},\qquad \mu_{BP}=-K-\frac{2t^2}{K}.
\end{equation}
At $n\to0$, equating $\mu_{BP}$ with $\mu_{\rm FL}=-4t$, we obtain the onset $K_c=(2+\sqrt2)t$, i.e., $\lambda_0\simeq0.27$, compared with $1/\pi\simeq0.32$ in the atomic limit. This shift is comparable to the width $\Delta\lambda_0\sim0.03$--$0.04$ of the coupling window in which two-fluid variational energies give FL--bipolaron coexistence~\cite{Prokofev2026}, so the $O(t^2/K)$ terms cannot be dropped. Two bipolarons on neighboring sites lose part of the virtual-hopping energy, because an electron cannot hop onto a doubly occupied neighbor. The two doubly occupied levels (four electrons) sum to $-8K-6t^2/K$, compared with $-8K-8t^2/K$ for separated bipolarons, which gives a Pauli-blocking repulsion
\begin{equation}
V_{\rm NN}=\frac{2t^2}{K}\qquad(\simeq0.7t\ \text{at}\ K=2.8\text{--}3t).
\label{eq:VNN}
\end{equation}
Further-neighbor terms are $O(t^4/K^3)$. Consequently, a dense $n=2$ bipolaron solid costs $2V_{\rm NN}$ per bipolaron relative to the checkerboard (local $n=1$), which keeps the full $-2t^2/K$, and at this order the bipolarons prefer checkerboard domains to fully packed ones.

\paragraph{Falicov--Kimball lattice gas.}
Let $w_i\in\{0,1\}$ be the bipolaron occupation. To $O(t^2/K)$ and neglecting bipolaron motion, Eq.~\eqref{eq:EBO} reduces to
\begin{multline}
H_{\rm FK}=-t\sum_{\langle ij\rangle\sigma}(1-w_i)(1-w_j)(c^\dagger_{i\sigma}c_{j\sigma}+{\rm h.c.})\\
-\frac K2\sum_i(1-w_i)\bar n_i^2+(E_{BP}-2\mu)\sum_iw_i\\
+V_{\rm NN}\sum_{\langle ij\rangle}w_iw_j+\delta H_{bc},
\label{eq:FK}
\end{multline}
a spinful Falicov--Kimball model~\cite{KennedyLieb1986,Lemberger1992,FreericksLiebUeltschi2002,FreericksLiebUeltschi2002PRL,WatsonLemanski1995,FreericksZlatic2003}. The immobile bipolarons exclude itinerant electrons from their sites ($U_{fc}=\infty$) and repel each other at nearest-neighbor distance, while the itinerant electrons, of mean density $\bar n_i$ on site $i$, feel the Hartree attraction. The term $\delta H_{bc}\simeq\frac{t^2}{2K}\sum_iw_i\sum_{\boldsymbol\delta}\bar n_{i+\boldsymbol\delta}$, with $\boldsymbol\delta$ the four nearest-neighbor vectors, is the Pauli-blocking reduction of a bipolaron's hopping gain by itinerant electrons on neighboring sites. A filled neighbor ($\bar n=2$) costs $t^2/K$, as it does for each bipolaron of a nearest-neighbor pair in Eq.~\eqref{eq:VNN}. In the pure spinless Falicov--Kimball model, without $V_{\rm NN}$ or a Hartree term, the ground states break translation symmetry: heavy and light particles segregate away from half filling for large enough repulsion~\cite{FreericksLiebUeltschi2002,FreericksLiebUeltschi2002PRL}, checkerboard order at half filling is proven for finite repulsion~\cite{KennedyLieb1986}, and restricted phase diagrams of the two-dimensional model show stripe phases~\cite{LemanskiFreericksBanach2002}. These results make broken translation symmetry plausible in Eq.~\eqref{eq:FK}, although they do not apply to it directly. At $U_{fc}=\infty$, all half-filled configurations of the pure model are degenerate, so a checkerboard here comes from $V_{\rm NN}$.

\paragraph{Consequences.}
In the static limit $\omega_0\to0$ at fixed $K$, the bipolarons do not move, so the ground state of Eq.~\eqref{eq:EBO} is a definite arrangement of classical bipolarons and realizes option (b). Section~\ref{sec:bo} identifies it as phase separation between an FL and bipolaron crystals or droplets.

\section{Born--Oppenheimer ground states}\label{sec:bo}
We now solve Eq.~\eqref{eq:EBO} without the $O(t^2/K)$ expansion, for three dispersions: the Einstein phonon and the dispersive phonons $\omega_0(\vq)=\omega_0+2\tau\sum_\alpha(1-\cos q_\alpha)$ with $\tau/t=+1/120$ and $-1/240$ used in Ref.~\cite{Prokofev2026}. Below, we quote $\tau$ in units of $t$ and use $K_0=g^2/\omega_0^2$ (Sec.~\ref{sec:model}) as the coupling for dispersive phonons. Throughout, $\omega_0=0.1t$, and for dispersive phonons, $\lambda_0$ uses the Fermi-surface average of $K(\vq)$.
We search for Born--Oppenheimer ground states by multistart and basin-hopping minimization on $16\times16$ lattices. Thermodynamic-limit coexistence boundaries come from the convex hull of the homogeneous FL and periodic bipolaron crystals with one bipolaron per cell of up to 20 sites, supplemented by targeted checks (Appendix~\ref{app:bo}). The resulting phase diagram is therefore the lowest-energy one among the states tested.

\paragraph{Single bipolaron.}
The energy of a single bipolaron crosses $-8t$ (two band-bottom electrons) at $K^*=3.34t$, i.e., $\lambda_0=0.266$, within about 2\% of the second-order estimate $K_c=(2+\sqrt2)t$.

\begin{figure*}
\includegraphics[width=\textwidth]{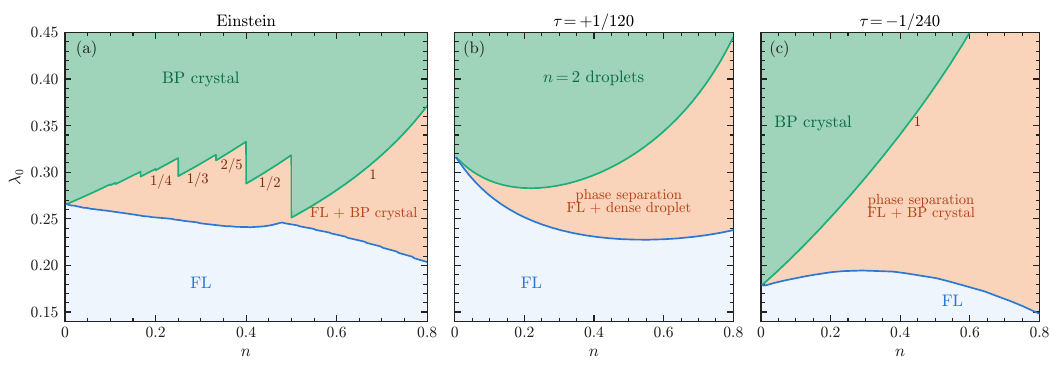}
\caption{Lowest-energy Born--Oppenheimer phase diagrams among the states tested, in the thermodynamic limit at $\omega_0=0.1t$, for (a)~the Einstein phonon and (b),(c)~dispersive phonons with $\tau=+1/120$ and $-1/240$. Blue: Fermi liquid (FL). Orange: an FL at $n_1$ coexisting with a BP crystal or dense droplet at $n_2$. Green: BP crystal or, in (b), $n=2$ droplets. Numbers give $n_2$ of the coexisting crystal.}
\label{fig:bo}
\end{figure*}

\begin{figure}
\includegraphics[width=\columnwidth]{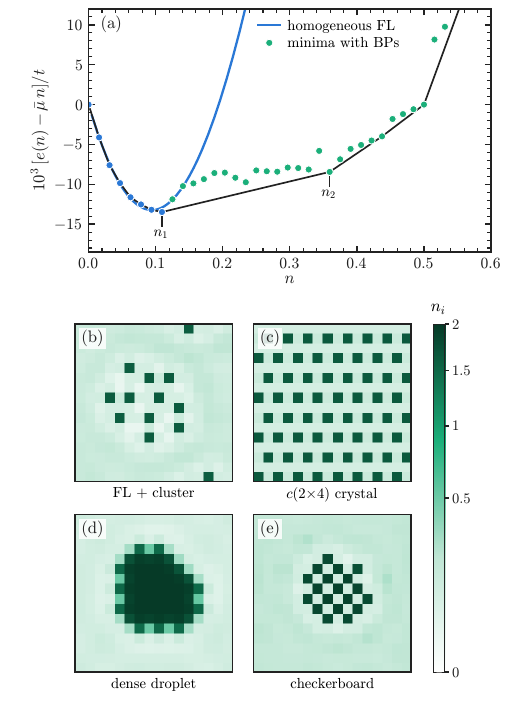}
\caption{Born--Oppenheimer ground states on $16\times16$ lattices. (a)~Energy per site, shifted by $\bar\mu n$ with $\bar\mu=e(0.5)/0.5$, for the Einstein phonon at $K=3t$: homogeneous Fermi liquid (FL, blue line), lowest states without (blue dots) and with (green dots) BPs, and their convex hull (black line). (b)--(e)~Site density $n_i$ (square-root scale) of (b)~a BP cluster in an FL (Einstein, $n=0.2$, $K=2.9t$), (c)~a $c(2\times4)$ crystal (Einstein, $n=0.5$, $K=2.8t$), (d)~a dense droplet ($\tau=+1/120$, $n=0.5$, $K_0=4t$), and (e)~a checkerboard droplet ($\tau=-1/240$, $n=0.3$, $K_0=1.8t$).}
\label{fig:bostates}
\end{figure}

\paragraph{Einstein phonon.}
The Maxwell construction gives coexistence between an FL at $n_1$ and an insulating bipolaron crystal at $n_2$ (Fig.~\ref{fig:bo}). As $K$ increases from $2.4t$ to $3.2t$, $n_1$ falls from 0.30 to 0.04 and the coexisting crystal becomes more dilute, progressing from the $c(2\times4)$ crystal ($n_2=\frac12$, cell vectors $(2,0)$ and $(1,2)$) through the $\sqrt5\times\sqrt5$ crystal ($\frac25$) to cells of $A=6$ and 8 sites ($\frac13$, $\frac14$). For $K\ge3.34t$, the FL is absent at all densities. Each of these crystals has an integer number of bipolarons per cell, so they are option~(b) states, band insulators in the folded zone. The bipolaron domains are not dense $n=2$ droplets, because an $n=2$ region loses the virtual-hopping energy of its bipolarons, i.e., pays $V_{\rm NN}$ per nearest-neighbor contact. Disordered bipolaron arrangements without nearest-neighbor pairs are metastable, only $10^{-3}$--$10^{-2}t$ per site above the crystal, a small scale that will matter at $T>0$. With basin hopping on $16\times16$ lattices, we find slab and cluster phase separation throughout the window (Fig.~\ref{fig:bostates}). On these lattices, the convex hull lies below all finite-lattice states between $n_1$ and $n_2$, because domain walls cost energy [Fig.~\ref{fig:bostates}(a)]. In terms of $\lambda_0$, the two-phase window is $\lambda_0\simeq0.24$--$0.33$ for $n\le0.5$. Unconstrained relaxations of larger cells, doped crystals, and crystal--FL slabs leave $n_1$ and $n_2$ unchanged (Appendix~\ref{app:bo}). The slabs have a positive interface tension, $\sigma\simeq0.02$--$0.03t$ per lattice spacing, so the coexistence is macroscopic phase separation. The uniform branch is locally stable at $n_1$, so the transition out of the FL is first order.

\paragraph{Dispersive phonons.}
For $\tau=+1/120$, isolated bipolarons are unbound for $K_0\le4t$, and no crystal or periodic texture we tested undercuts the hull of the uniform branch, so the coexistence can be found in closed form. By particle--hole symmetry of $e_{\rm kin}$, the uniform energy $e(n)=e_{\rm kin}(n)-K_0n^2/2$ satisfies $h(2-n)=h(n)$ for $h(n)=e(n)+K_0n$, and since $h''(1)=1/[2N_F(1)]-K_0<0$ (van Hove), $h$ is a symmetric double well. The tie line therefore joins $n_1$ and $n_2=2-n_1$, fixed by $h'(n_1)=0$, which gives
\begin{equation}
K_0=-\frac{\varepsilon_F(n_1)}{1-n_1}.
\label{eq:tieline}
\end{equation}
The window closes ($n_1\to0$) at $K_0=4t$. The droplet is a nearly filled band whose hole Fermi volume obeys Luttinger's theorem with the local density, and it becomes a homogeneous $n=2$ bipolaron state only at $K_0=4t$. On $16\times16$ lattices, we see a single compact droplet, with the density structure factor $C(\vq)$ peaked at the smallest $\vq$ [Fig.~\ref{fig:bostates}(d)]. There, the droplet surface energy shifts the window to larger $K_0$.

For $\tau=-1/240$, the FL coexists with a checkerboard bipolaron crystal ($\vQ=(\pi,\pi)$, $n_2=1$), with an onset at $\lambda_0\simeq0.18$--$0.20$. On finite lattices, we find compact checkerboard droplets.

\paragraph{Fermi volume.}
We have checked the Fermi volume directly. In every Born--Oppenheimer ground state the number of bound orbitals equals the number of bipolarons, and the density inferred from the itinerant Fermi volume equals the measured mean density of the FL region. Luttinger's theorem thus holds phase by phase. The missing Fermi volume is the charge, and the area, taken up by bipolaron domains, as Sec.~\ref{sec:flux} requires.

\section{Nonzero phonon frequency}\label{sec:tunneling}
\paragraph{Bipolaron tunneling.}
The analysis of Secs.~\ref{sec:adiabatic} and~\ref{sec:bo} requires the bipolarons to be classical. Since a bipolaron moves only together with its lattice distortion, in the adiabatic regime its motion proceeds by tunneling through the Born--Oppenheimer landscape between minima separated by $|\Delta X|\sim2\sqrt{2K}/\omega_0$. With the scaled coordinate $y_i=\omega_0X_i/\sqrt K$, one has $gX_i=Ky_i$ and an elastic energy $K\sum_iy_i^2/2$, so $E_{\rm BO}$ depends only on $K/t$ and $\{y_i\}$, and the many-dimensional WKB exponent~\cite{BanksBenderWu1973} of the tunneling amplitude $J\sim\omega_0e^{-S}$ is
\begin{equation}
S=\frac{\sqrt K}{\omega_0}\mathcal A(K/t),\quad \mathcal A=\min_{\rm paths}\int\!\sqrt{2[E_{\rm BO}(y)-E_0]}\,|dy|.
\label{eq:S}
\end{equation}
Near the onset, $\sqrt K\mathcal A$ is much smaller than $2K$, so the Lang--Firsov estimate $J\propto e^{-2K/\omega_0}$ would underestimate $J$ by many orders of magnitude. We therefore compute $\mathcal A$ on the full landscape (Appendix~\ref{app:bo}).

\begin{figure}
\includegraphics[width=\columnwidth]{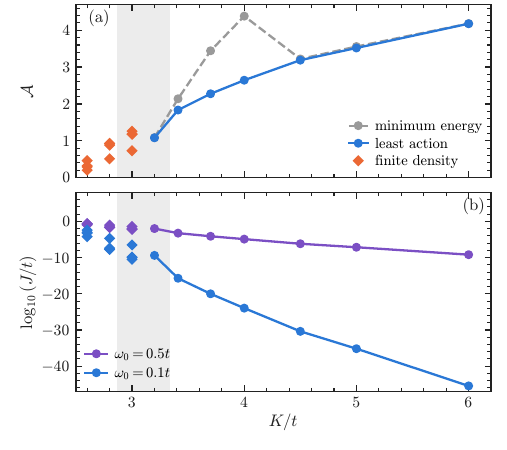}
\caption{Born--Oppenheimer tunneling. (a)~Jacobi length $\mathcal A$ of one BP hopping to a neighboring site ($8\times8$ torus) along the minimum-energy (dashed) and least-action (solid) paths, and of the finite-density processes of Table~\ref{tab:defects} (diamonds). Gray: isolated BP metastable. (b)~Tunneling amplitude $J=\omega_0e^{-S}$ of the same processes.}
\label{fig:tunnel}
\end{figure}
An isolated bipolaron is stable only above $K^*=3.34t$, and already at $K=3.41t$ its hop has $S(\omega_0=0.1t)\simeq34$, i.e., $J\simeq2\times10^{-16}t$ (Fig.~\ref{fig:tunnel}). The Einstein-phonon coexistence window of Sec.~\ref{sec:bo}, however, lies at $K=2.4$--$3.2t$, below $K^*$, where bipolarons are stabilized collectively. The relevant processes there are the motion of defects in the bipolaron crystal and the motion of the crystal--FL interface, which proceeds by conversion of a bipolaron into two band electrons. We computed their least-action paths on commensurate tori and crystal--FL slabs (Appendix~\ref{app:bo}, Table~\ref{tab:defects}). At $\omega_0=0.1t$, defects move with $J\lesssim4\times10^{-8}t$ at $K=2.8t$ and $J\lesssim1.4\times10^{-10}t$ at $K=3t$ [Fig.~\ref{fig:tunnel}(b)]. The smallest splittings we found between the arrangements they connect or compete with are $1.4\times10^{-2}t$ (vacancy configurations) at $K=2.8t$ and $2\times10^{-4}t$ per bipolaron (a two-bipolaron crystal) at $K=3t$, so at each $K$ defect motion is slower by more than five orders of magnitude. Interface conversion is faster ($J\simeq10^{-5}$--$10^{-7}t$) and connects nearly degenerate states, but interface fluctuations do not restore translation symmetry inside the coexisting phases.

\paragraph{Scale separation.}
These calculations establish a separation of scales, although an exponentially small stiffness is still nonzero at $T=0$. At $\omega_0=0.1t$ and $K=2.8t$, the scales are ordered as $J_{\rm b}\ll\Delta E_{\rm arr}\ll V_{\rm NN}<K$. Here $J_{\rm b}\lesssim4\times10^{-8}t$ is the largest $J$ among defect processes in the bulk crystal, $\Delta E_{\rm arr}\gtrsim1.4\times10^{-2}t$ is the smallest splitting we found between the arrangements connected by or competing with those processes, and $V_{\rm NN}\simeq0.7t$ is the repulsion of Eq.~\eqref{eq:VNN}. At $K=3t$, both are smaller, $J_{\rm b}\lesssim1.4\times10^{-10}t$ and $\Delta E_{\rm arr}\gtrsim2\times10^{-4}t$ per bipolaron, with the same ordering. The classical lattice gas is then the expected continuation of the static result, and we therefore predict option (b) at $\omega_0=0.1t$ for $K\gtrsim2.8t$.

\section{Discussion}\label{sec:discussion}
\paragraph{Small Fermi surfaces from bipolaron formation.}
In electron--phonon systems, the onset of bipolaron formation cannot produce a translation-invariant metal whose only low-energy structure is a Luttinger-violating Fermi surface. The residual momentum $2\pi\nb L_y$ of Eq.~\eqref{eq:deficit} must be carried by something else. In the static limit of the Holstein model, this role is played by broken translation symmetry, and we predict the same at small $\omega_0$ away from the lower end of the coexistence window. For the Einstein phonon, the bipolarons form insulating crystals that coexist with the FL, while for $\tau=+1/120$, the FL coexists with a dense droplet that is a nearly filled band rather than a collection of bipolarons. The small Fermi surface is that of the FL domains. Its volume is set by $n_1$, not by the average density, and its spectral weight is reduced by the FL area fraction $x$, so that the itinerant density per site of the whole sample is $xn_1$ while the Fermi volume per spin in the metallic domain is $n_1/2$. These statements refer to the normal state. At $\omega_0=0.1t$, the FL domains become Eliashberg superconductors below $T_c^{\rm FL}\simeq(5$--$6)\times10^{-4}t$ (Appendix~\ref{app:eliash}). This scale is comparable to the arrangement energies of Sec.~\ref{sec:bo}, and the pairing is unrelated to bipolaron condensation, whose stiffness is bounded by $J_{\rm b}\nb$ (Sec.~\ref{sec:tunneling}).

For this reason, a volume-averaged probe, such as the momentum distribution in quantum Monte Carlo or ARPES on an inhomogeneous sample, can mimic a Luttinger violation. It shows a sharp Fermi surface at $k_F(n_1)$ that encloses fewer states than $n/2$, and such data alone cannot distinguish options (b) and (c). The discriminating observables are thermodynamic and structural. Phase separation shows up as a flat $\mu(n)$, i.e., a jump in $n(\mu)$ at fixed $\mu$, with bimodal number distributions and growth of $C(\vq\to0)$ on finite lattices, and bipolaron crystals show up as Bragg peaks at the crystal wave vectors of Sec.~\ref{sec:bo}. A topologically ordered bipolaron sector would instead show the fingerprints listed in Sec.~\ref{sec:flux}. Such a phonon-driven bosonic FL$^*$ remains possible in principle, but it requires mobile bipolarons, as at $\omega_0\gtrsim t$ or with bond coupling~\cite{Bonca2000,Sous2018,ZhangPRX2023}, and most plausibly a frustrated lattice at fractional bipolaron filling~\cite{BFG2002}. With long-range Coulomb repulsion the macroscopic phase separation becomes mesoscale charge order~\cite{EmeryKivelson1993}, which is still option (b).

\paragraph{Two-fluid variational states.}
A simple description of this regime combines a uniform FL of density $\nfl$ with localized bipolarons at equal chemical potential, $\mu_{\rm FL}(\nfl)=\mu_{BP}$, with $\mu_{\rm FL}(n)=e'(n)$ on the uniform branch. Such mixed states are the lowest variational states between the FL and the bipolaron phase in Refs.~\cite{Prokofev2026,Chubukov2026PRB}. In the language of Sec.~\ref{sec:flux}, localized bipolarons sit at integer local filling and the FL obeys Luttinger's theorem with its own density $\nfl$, so the Fermi volume looks too small only when it is normalized by the average density. Variants with checkerboard order (local $n=1$) have $m=2$ and $m\nb=1$ and also satisfy~(b). In a homogeneous interpretation, with bipolarons dispersed through the FL at generic $\nb$, Eq.~\eqref{eq:deficit} requires additional structure. Spatial separation, anticipated in Ref.~\cite{Chubukov2026PRB}, is the form that structure takes in the Born--Oppenheimer solution.

For $\tau=+1/120$, the two descriptions can be compared exactly. The bipolaron partner is then the homogeneous $n=2$ state, with energy $-K_0$ per electron, so the mixed-state condition is $e'(\nfl)=-K_0$. Because $h(n)$ is symmetric about $n=1$, the common slope of the tie line is also $-K_0$, and the condition reduces to Eq.~\eqref{eq:tieline}. The coincidence relies on the particle--hole symmetry of $h$, since a Maxwell construction against a phase fixed at $n=2$ would give a different $n_1$. The two constructions therefore share their boundaries, $n_1(K_0)=\nfl(K_0)$, and both windows close at $K_0=4t$. Inside the window they differ: the dense phase is a compressible, nearly filled band at $2-n_1$ (Sec.~\ref{sec:bo}), and for every $K_0<4t$ the $n=2$ state lies above the hull. For the Einstein phonon and for $\tau=-1/240$, the Born--Oppenheimer onset lies below the variational one (variational onsets $\lambda_0=0.32$--$0.36$ and $0.20$--$0.23$~\cite{Prokofev2026}), mainly because of the $O(t^2/K)$ terms of Sec.~\ref{sec:adiabatic}. Both approaches find that the homogeneous Migdal--Eliashberg FL ceases to be the ground state at finite coupling, but they differ in the state beyond the instability.

\section{Conclusions}\label{sec:conclusions}
Oshikawa's flux argument carries over to electron--phonon systems unchanged, with the neutral phonons as spectators. If the electrons form a conventional Fermi sea smaller than their density, the leftover momentum must reside in other low-energy degrees of freedom: a broken symmetry, a topologically ordered sector, or further gapless modes. In the static limit of the Holstein model, the bipolarons are classical, and among the states we tested the energy is lowest for phase separation. An FL coexists with bipolaron crystals or droplets, and each phase obeys Luttinger's theorem with its own density. For $\tau=+1/120$, the particle--hole symmetry of the band fixes the coexistence boundaries analytically. They agree with those of the two-fluid variational state of Refs.~\cite{Prokofev2026,Chubukov2026PRB}, although the dense phase is a compressible, nearly filled band and not an $n=2$ bipolaron state. At $\omega_0=0.1t$, the static result should persist in the upper part of the coexistence window, where bipolaron defects move too slowly to compete with the arrangement energies. It may fail at the lower end of the window and at $\omega_0=0.5t$.

\begin{acknowledgments}
M.d.S. acknowledges support from the Siyuan Postdoctoral Fellowship (Overseas Talent Introduction) of Shanghai Jiao Tong University.
\end{acknowledgments}

\section*{Data availability}
The data that support the findings of this article are not publicly available. The data are available from the author upon reasonable request.

\appendix

\section{Born--Oppenheimer numerics}\label{app:bo}
This appendix gives the details of the Born--Oppenheimer calculations of Secs.~\ref{sec:adiabatic}--\ref{sec:tunneling}. We minimize Eq.~\eqref{eq:EBO} for the three phonon dispersions of Sec.~\ref{sec:bo}.

\paragraph{Self-consistent minimization.}
Because $-\frac12\sum_{ij}n_iK_{ij}n_j$ is concave, plain self-consistent iteration is a descent method, which guarantees convergence to a stationary point but not necessarily to a minimum. An exactly uniform seed, for example, remains uniform even when a density wave would lower the energy. Our seeds are therefore never exactly symmetric, and we test local stability explicitly.
\par A self-consistent solution is a local minimum if and only if the largest eigenvalue $\lambda_{\max}$ of $K^{1/2}\chi K^{1/2}$ is below 1, with $\chi$ the static density response of the self-consistent orbitals. Converged crystals give $\lambda_{\max}=0.46$--$0.60$ and return to the same energy after random perturbations of the density. For the uniform branch in the thermodynamic limit, $\lambda_{\max}=\max_\vq K(\vq)\chi_0(\vq)$ [test (iv) below]. On $24\times24$ lattices a few uniform states have $\lambda_{\max}=1.05$--$1.07$ because of discrete levels at the Fermi energy. They relax to a weak modulation that lowers the energy by less than $10^{-5}t$ per site, and $\lambda_{\max}$ falls toward the thermodynamic value with increasing $L$.
\par For finite lattices, we use $16\times16$ sites with twisted boundary conditions and $25$--$35$ structured and random starts per point, followed by basin-hopping Monte Carlo (moves that create, annihilate, or relocate one bipolaron).
\par For the thermodynamic limit, we compute the Born--Oppenheimer energies of all bipolaron crystals with one bipolaron per supercell (area $A\le20$) in the Bloch basis, and their convex hull with the analytic homogeneous FL gives the Maxwell construction. For dispersive phonons, the cell interaction matrix is obtained by folding $K(\vr)$ from an $M\times M$ torus with $M$ a multiple of $A$, which is exact for every supercell. The multi-bipolaron, doped-crystal and texture checks below use a general Bloch-basis solver with Fermi occupation of all bands on converged $k$ meshes. It reproduces the one-bipolaron crystal energies, the finite-torus energies, and the analytic FL to $10^{-6}$ or better. As an independent check, $e(n)$ at fixed $K$ on $16\times16$ lattices is visibly nonconvex, with coexistence densities that agree to within $0.01$--$0.02$.

\paragraph{Tests of the variational space.}
The tests summarized in Sec.~\ref{sec:bo} were done at $K=2.4$--$3.2t$ (Einstein) and $K_0=3.0$--$3.8t$ ($\tau=+1/120$), and energies are quoted relative to the hull of Fig.~\ref{fig:bo}. 
\par (i)~We enumerated all symmetry-inequivalent periodic arrangements with two bipolarons per cell of up to 40 sites and three per cell of up to 30 sites, and, at $K=2.8t$ and $3t$, four per cell of up to 24 sites. Approximately $10^5$ unconstrained self-consistent relaxations were performed, including arrangements with inequivalent sites, dimers, rows, diagonal chains, and compact blocks. Inside the coexistence windows, none lowers the hull by more than $3\times10^{-5}t$ per site, and $n_1$ and $n_2$ are unchanged. At $K=3t$, a cell with two inequivalent bipolarons at the same $n_2=\frac13$ lies $3\times10^{-5}t$ per site below the $A=6$ crystal and replaces it as the coexisting phase. Above $n_2$, multi-bipolaron crystals with diagonal pairs lower the hull by up to $2\times10^{-3}t$ per site, which changes the sequence of crystals in the pure solid but not the boundaries. 
\par (ii)~Crystals with partially filled reconstructed bands, obtained by doping the insulating crystals by $-0.1$ to $+0.3$ electrons per site, lie at least $3\times10^{-3}t$ per site above the hull, so the coexisting phase is the undoped insulator.
\par (iii)~Slab textures that alternate the $\sqrt5\times\sqrt5$ crystal and the FL at $K=2.8t$ give a positive interface tension, $\sigma\simeq0.02$--$0.03t$ per lattice spacing, independent of the period from 18 to 89 lattice spacings. Macroscopic phase separation is therefore preferred to periodic textures. For $\tau=+1/120$, 224 stripe and block textures and all crystals with one or two bipolarons per cell lie at least $0.02t$ per site above the hull. 
\par (iv)~The uniform branch is a true local minimum at the coexistence density. The second variation of Eq.~\eqref{eq:EBO} about the uniform state is $(2N)^{-1}\sum_\vq|\delta n_\vq|^2[\chi_0(\vq)^{-1}-K(\vq)]$, with $\chi_0$ the spin-summed static Lindhard function, and $\max_\vq K(\vq)\chi_0(\vq)$ at $n_1$ is $0.53$--$0.64$ for the Einstein phonon, $0.65$--$0.71$ for $\tau=+1/120$, and $0.48$--$0.88$ for $\tau=-1/240$. The transition out of the FL is therefore first order rather than a density-wave instability, and the converged crystals pass the Hessian test described above.

\paragraph{Tunneling paths.}
The tunneling action of Eq.~\eqref{eq:S} is computed in the scaled coordinates $y_i$ of Sec.~\ref{sec:tunneling}. We first locate the minimum-energy path with a climbing-image nudged elastic band~\cite{JonssonMillsJacobsen1998,Henkelman2000}, then minimize the Jacobi length $\mathcal A$ directly, starting from that path, with $E_0$ the energy of the higher end state.
\par For the isolated bipolaron [Fig.~\ref{fig:tunnel}(a)], we use an $8\times8$ torus. For the finite-density processes (Table~\ref{tab:defects}), the crystals are placed on commensurate $10\times10$ and $12\times12$ tori at fixed electron number, and interface processes on $22\times10$ and $24\times9$ crystal--FL slabs held at the coexistence chemical potential $\mu=\varepsilon_F(n_1)-Kn_1$, averaged over four or more twists along the interface. Every end state is a local minimum with positive Hessian. Intermediate minima along a path are relaxed, and the path is split into segments at those minima.

\paragraph{Finite-density processes.}
Table~\ref{tab:defects} lists the processes relevant in the coexistence window of Sec.~\ref{sec:bo}: the motion of defects in the bipolaron crystal and the conversion of a bipolaron at the crystal--FL interface into two band electrons, by which the interface moves. Equation~\eqref{eq:S} holds unchanged for these many-site paths, since $E_{\rm BO}$ depends only on $K/t$ and $\{y_i\}$. At $K=2.8$--$3t$, the barriers are $E_B\simeq0.15$--$0.5t$ and $\mathcal A\simeq0.5$--$1.3$, so $S(\omega_0=0.1t)\simeq9$--$22$ and $J\simeq10^{-5}$--$10^{-11}t$. Interface hops pass through the dissolved state, in which the bipolaron has dissociated into two itinerant electrons, so interface motion proceeds by conversion.
\par These rates must be compared with the energy differences between the states they connect, not with $V_{\rm NN}$. Below checkerboard filling, many arrangements have no nearest-neighbor pairs, and $V_{\rm NN}$ does not split them. Within that manifold, inequivalent vacancy configurations differ by $\simeq0.01t$, relaxed disordered arrangements lie $\gtrsim3\times10^{-3}t$ per site ($\gtrsim0.02t$ per bipolaron) above the crystal, and the closest competing crystal we found, the two-bipolaron cell at $K=3t$ of test (i) above, lies only $3\times10^{-5}t$ per site ($2\times10^{-4}t$ per bipolaron) away. Vacancy, Frenkel-pair, and interstitial formation cost $0.04$--$1t$.
\par At $\omega_0=0.1t$ and $K=2.8$--$3t$, vacancy hops ($J\simeq10^{-8}$--$10^{-10}t$) and Frenkel hops ($J\simeq4\times10^{-8}$--$4\times10^{-11}t$) are slower than the smallest splitting at the same $K$ by orders of magnitude: $4\times10^{-8}t$ against $1.4\times10^{-2}t$ at $K=2.8t$ and $1.4\times10^{-10}t$ against $2\times10^{-4}t$ at $K=3t$.
\par Interface motion is different. At the coexistence chemical potential, moving the interface by one row costs no bulk free energy, so interface conversion ($J\simeq10^{-5}$--$10^{-7}t$) connects nearly degenerate states. Its rate sets how fast an interface can move, but interface fluctuations do not restore translation symmetry inside the coexisting phases.
\par The margin closes toward the lower end of the coexistence window. At $K=2.6t$, where the isolated pair is no longer metastable, vacancy and interface barriers are only $0.02$--$0.06t$, $S\simeq3$--$5$, and $J$ comes within an order of magnitude of the $10^{-2}t$ splittings. 
At $\omega_0=0.5t$, every process in Table~\ref{tab:defects} has $S\lesssim5$ and $J\sim10^{-2}$--$10^{-1}t$, comparable to the splittings, and WKB is not controlled.

\begin{table}
\caption{Born--Oppenheimer tunneling at finite density (Einstein phonon). Vacancy hops (a bipolaron next to a vacancy moving one step, into a split-vacancy state), vacancy flips (between the two degenerate split-vacancy states), and Frenkel hops (a crystal bipolaron moving to a nearest-neighbor site) are computed in the $\sqrt5\times\sqrt5$ ($K\le2.8t$, $10\times10$ torus) and $A=6$ ($K=3t$, $12\times12$) crystals. Interface conversion uses crystal--FL slabs at the coexistence chemical potential, averaged over twists. $\Delta E$ is the energy of the final minus the initial state and $\mathcal A$ the least-action Jacobi length, so $S=\sqrt K\mathcal A/\omega_0$ and $J=\omega_0e^{-S}$.}
\label{tab:defects}
\begin{ruledtabular}
\begin{tabular}{lcccccc}
process & $K/t$ & $\Delta E/t$ & $E_B/t$ & $\mathcal A$ & $S(0.1t)$ & $S(0.5t)$\\ \hline
vacancy hop & 2.6 & $+0.007$ & 0.05 & 0.32 & 5.1 & 1.0\\
 & 2.8 & $+0.014$ & 0.19 & 0.93 & 15.6 & 3.1\\
 & 3.0 & $-0.009$ & 0.24 & 1.18 & 20.5 & 4.1\\
vacancy flip & 2.6 & 0 & 0.02 & 0.20 & 3.2 & 0.6\\
 & 2.8 & 0 & 0.15 & 0.92 & 15.4 & 3.1\\
 & 3.0 & 0 & 0.21 & 1.18 & 20.4 & 4.1\\
Frenkel hop & 2.6 & $+0.233$ & 0.37 & 0.46 & 7.4 & 1.5\\
 & 2.8 & $+0.197$ & 0.49 & 0.88 & 14.8 & 3.0\\
 & 3.0 & $+0.078$ & 0.48 & 1.26 & 21.8 & 4.4\\
interface conversion & 2.6 & $-0.010$ & 0.06 & 0.29 & 4.8 & 1.0\\
 & 2.8 & $-0.018$ & 0.14 & 0.51 & 8.6 & 1.7\\
 & 3.0 & $+0.007$ & 0.23 & 0.73 & 12.7 & 2.5
\end{tabular}
\end{ruledtabular}
\end{table}

\section{Eliashberg estimate of $T_c^{\rm FL}$}\label{app:eliash}
This appendix estimates the superconducting transition temperature of the FL domains quoted in Sec.~\ref{sec:discussion}. We treat each domain as a uniform metal at the coexistence density $n_1$ with the Einstein phonon, and we neglect the Coulomb repulsion.

\paragraph{Eliashberg equations.}
Integrating out the phonons of Eq.~\eqref{eq:H} gives an on-site retarded attraction
\begin{equation}
V(\Omega)=\frac{g^2}{\omega_0^2+\Omega^2}=K\,\frac{\omega_0^2}{\omega_0^2+\Omega^2},
\label{eq:Vret}
\end{equation}
with $\Omega$ a bosonic Matsubara frequency. Because the coupling is local, the Migdal--Eliashberg self-energy does not depend on momentum~\cite{Migdal1958,Eliashberg1960}. We absorb its static Hartree part into $\mu$ and neglect its particle--hole asymmetric part. At $T_c$, the renormalization $Z_n$ and the anomalous self-energy $\phi_n$ at $\omega_n=\pi T(2n+1)$ then obey
\begin{align}
Z_n\omega_n&=\omega_n+T\sum_mV(\omega_n-\omega_m)\,\tilde\omega_m I(\tilde\omega_m),\label{eq:Zeq}\\
\phi_n&=T\sum_mV(\omega_n-\omega_m)\,I(\tilde\omega_m)\,\phi_m,\label{eq:phieq}
\end{align}
with $\tilde\omega_m=Z_m\omega_m$ and $I(\tilde\omega)=\int d\varepsilon\,N(\varepsilon)/[\tilde\omega^2+(\varepsilon-\mu)^2]$, where $N(\varepsilon)$ is the density of states per spin per site. $T_c$ is the highest temperature at which Eq.~\eqref{eq:phieq} has a nonzero solution. For a band much wider than $\omega_0$, $I(\tilde\omega)=\pi N_F/|\tilde\omega|$ and the equations take the standard form
\begin{align}
Z_n&=1+\frac{\pi T}{\omega_n}\sum_m\lambda(\omega_n-\omega_m)\,{\rm sgn}\,\omega_m,\\
\phi_n&=\pi T\sum_m\lambda(\omega_n-\omega_m)\frac{\phi_m}{|\omega_m|Z_m},\label{eq:phiflat}
\end{align}
with $\lambda(\Omega)=\lambda\,\omega_0^2/(\omega_0^2+\Omega^2)$. The coupling $\lambda=N_F(n_1)K$ is $\lambda_0$ of Sec.~\ref{sec:model} evaluated at the density of the domain.

\paragraph{Weak coupling.}
For $\lambda\ll1$, the sum in Eq.~\eqref{eq:phiflat} is dominated by $|\omega_m|\ll\omega_0$, so $\phi_n\simeq\phi_0\,\omega_0^2/(\omega_0^2+\omega_n^2)$ and $T_c$ follows from
\begin{equation}
1=\lambda\,\pi T\sum_m\frac{1}{|\omega_m|Z_m}\Big(\frac{\omega_0^2}{\omega_0^2+\omega_m^2}\Big)^2 .
\end{equation}
With $Z_m=1$, the sum equals $\ln(2e^{\gamma}\omega_0/\pi T)-\frac12$ up to corrections of order $(T/\omega_0)^2$, which gives $T_c=(2e^{\gamma}/\pi)\,e^{-1/2}\,\omega_0e^{-1/\lambda}\simeq0.69\,\omega_0e^{-1/\lambda}$. The factor $e^{-1/2}$ reflects the frequency dependence of the gap and replaces the BCS prefactor $1.13$~\cite{WangChubukov2013,Marsiglio2018,Chubukov2026PRB}. The mass renormalization $Z_m\simeq1+\lambda$ at $|\omega_m|\ll\omega_0$ replaces $\lambda$ by $\lambda/(1+\lambda)$ in the exponent, so that~\cite{Marsiglio2018}
\begin{equation}
T_c\simeq0.69\,\omega_0\,e^{-(1+\lambda)/\lambda}\simeq0.25\,\omega_0\,e^{-1/\lambda}.
\label{eq:Tcweak}
\end{equation}

\paragraph{Fermi-liquid domains.}
Table~\ref{tab:tc} lists $T_c^{\rm FL}$ at $\omega_0=0.1t$ for the coexisting FL of Sec.~\ref{sec:bo}. We solved Eqs.~\eqref{eq:Zeq} and \eqref{eq:phieq} both for a wide band and with the square-lattice $N(\varepsilon)$ at $\mu=\varepsilon_F(n_1)$, keeping Matsubara frequencies up to $12\omega_0$. Doubling or quadrupling this cutoff changes $T_c$ by less than $1\%$. Because $N_F$ varies little near the band bottom, $\lambda$ stays between $0.245$ and $0.262$ across the window, and $T_c^{\rm FL}\simeq(5$--$6)\times10^{-4}t$. The two densities of states give the same $T_c$ to within $2\%$, and Eq.~\eqref{eq:Tcweak} is within about $10\%$ of both. Migdal's parameter $\omega_0/\varepsilon_F(n_1)$ is small except at the largest $K$, where the domain is dilute, so the entry for $K=3.2t$ is only indicative.

\begin{table}
\caption{Eliashberg $T_c$ of the FL domains at $\omega_0=0.1t$ (Einstein phonon). $n_1$ is the coexistence density of Sec.~\ref{sec:bo}, $\lambda=N_F(n_1)K$, and $\varepsilon_F$ is measured from the band bottom. The last three columns give Eq.~\eqref{eq:Tcweak} and the numerical solution of Eqs.~\eqref{eq:Zeq} and \eqref{eq:phieq} for a wide band and for the square-lattice density of states, in units of $10^{-4}t$.}
\label{tab:tc}
\begin{ruledtabular}
\begin{tabular}{ccccccc}
$K/t$ & $n_1$ & $\lambda$ & $\omega_0/\varepsilon_F$ & Eq.~\eqref{eq:Tcweak} & wide band & lattice\\ \hline
2.4 & 0.298 & 0.245 & 0.06 & 4.3 & 4.7 & 4.7\\
2.6 & 0.229 & 0.250 & 0.08 & 4.7 & 5.1 & 5.1\\
2.8 & 0.160 & 0.254 & 0.11 & 4.9 & 5.4 & 5.4\\
3.0 & 0.098 & 0.258 & 0.17 & 5.3 & 5.8 & 5.9\\
3.2 & 0.038 & 0.262 & 0.43 & 5.6 & 6.1 & 6.3
\end{tabular}
\end{ruledtabular}
\end{table}


\begin{thebibliography}{58}%
\makeatletter
\providecommand \@ifxundefined [1]{%
 \@ifx{#1\undefined}
}%
\providecommand \@ifnum [1]{%
 \ifnum #1\expandafter \@firstoftwo
 \else \expandafter \@secondoftwo
 \fi
}%
\providecommand \@ifx [1]{%
 \ifx #1\expandafter \@firstoftwo
 \else \expandafter \@secondoftwo
 \fi
}%
\providecommand \natexlab [1]{#1}%
\providecommand \enquote  [1]{``#1''}%
\providecommand \bibnamefont  [1]{#1}%
\providecommand \bibfnamefont [1]{#1}%
\providecommand \citenamefont [1]{#1}%
\providecommand \href@noop [0]{\@secondoftwo}%
\providecommand \href [0]{\begingroup \@sanitize@url \@href}%
\providecommand \@href[1]{\@@startlink{#1}\@@href}%
\providecommand \@@href[1]{\endgroup#1\@@endlink}%
\providecommand \@sanitize@url [0]{\catcode `\\12\catcode `\$12\catcode
  `\&12\catcode `\#12\catcode `\^12\catcode `\_12\catcode `\%12\relax}%
\providecommand \@@startlink[1]{}%
\providecommand \@@endlink[0]{}%
\providecommand \url  [0]{\begingroup\@sanitize@url \@url }%
\providecommand \@url [1]{\endgroup\@href {#1}{\urlprefix }}%
\providecommand \urlprefix  [0]{URL }%
\providecommand \Eprint [0]{\href }%
\providecommand \doibase [0]{https://doi.org/}%
\providecommand \selectlanguage [0]{\@gobble}%
\providecommand \bibinfo  [0]{\@secondoftwo}%
\providecommand \bibfield  [0]{\@secondoftwo}%
\providecommand \translation [1]{[#1]}%
\providecommand \BibitemOpen [0]{}%
\providecommand \bibitemStop [0]{}%
\providecommand \bibitemNoStop [0]{.\EOS\space}%
\providecommand \EOS [0]{\spacefactor3000\relax}%
\providecommand \BibitemShut  [1]{\csname bibitem#1\endcsname}%
\let\auto@bib@innerbib\@empty
\bibitem [{\citenamefont {Migdal}(1958)}]{Migdal1958}%
  \BibitemOpen
  \bibfield  {author} {\bibinfo {author} {\bibfnamefont {A.~B.}\ \bibnamefont
  {Migdal}},\ }\bibfield  {title} {\bibinfo {title} {Interaction between
  electrons and lattice vibrations in a normal metal},\ }\href@noop {}
  {\bibfield  {journal} {\bibinfo  {journal} {Sov. Phys. JETP}\ }\textbf
  {\bibinfo {volume} {7}},\ \bibinfo {pages} {996} (\bibinfo {year}
  {1958})}\BibitemShut {NoStop}%
\bibitem [{\citenamefont {Eliashberg}(1960)}]{Eliashberg1960}%
  \BibitemOpen
  \bibfield  {author} {\bibinfo {author} {\bibfnamefont {G.~M.}\ \bibnamefont
  {Eliashberg}},\ }\bibfield  {title} {\bibinfo {title} {Interactions between
  electrons and lattice vibrations in a superconductor},\ }\href@noop {}
  {\bibfield  {journal} {\bibinfo  {journal} {Sov. Phys. JETP}\ }\textbf
  {\bibinfo {volume} {11}},\ \bibinfo {pages} {696} (\bibinfo {year}
  {1960})}\BibitemShut {NoStop}%
\bibitem [{\citenamefont {Holstein}(1959)}]{Holstein1959}%
  \BibitemOpen
  \bibfield  {author} {\bibinfo {author} {\bibfnamefont {T.}~\bibnamefont
  {Holstein}},\ }\bibfield  {title} {\bibinfo {title} {Studies of polaron
  motion: Part {I}. {T}he molecular-crystal model},\ }\href
  {https://doi.org/10.1016/0003-4916(59)90002-8} {\bibfield  {journal}
  {\bibinfo  {journal} {Ann. Phys. (N.Y.)}\ }\textbf {\bibinfo {volume} {8}},\
  \bibinfo {pages} {325} (\bibinfo {year} {1959})}\BibitemShut {NoStop}%
\bibitem [{\citenamefont {Lang}\ and\ \citenamefont
  {Firsov}(1963)}]{LangFirsov1963}%
  \BibitemOpen
  \bibfield  {author} {\bibinfo {author} {\bibfnamefont {I.~G.}\ \bibnamefont
  {Lang}}\ and\ \bibinfo {author} {\bibfnamefont {Y.~A.}\ \bibnamefont
  {Firsov}},\ }\bibfield  {title} {\bibinfo {title} {Kinetic theory of
  semiconductors with low mobility},\ }\href@noop {} {\bibfield  {journal}
  {\bibinfo  {journal} {Sov. Phys. JETP}\ }\textbf {\bibinfo {volume} {16}},\
  \bibinfo {pages} {1301} (\bibinfo {year} {1963})},\ \bibinfo {note} {[Zh.
  Eksp. Teor. Fiz. \textbf{43}, 1843 (1962)]}\BibitemShut {NoStop}%
\bibitem [{\citenamefont {Alexandrov}\ and\ \citenamefont
  {Mott}(1995)}]{AlexandrovMott1995}%
  \BibitemOpen
  \bibfield  {author} {\bibinfo {author} {\bibfnamefont {A.~S.}\ \bibnamefont
  {Alexandrov}}\ and\ \bibinfo {author} {\bibfnamefont {N.~F.}\ \bibnamefont
  {Mott}},\ }\href {https://doi.org/10.1142/2784} {\emph {\bibinfo {title}
  {Polarons and Bipolarons}}}\ (\bibinfo  {publisher} {World Scientific},\
  \bibinfo {address} {Singapore},\ \bibinfo {year} {1995})\BibitemShut
  {NoStop}%
\bibitem [{\citenamefont {Micnas}\ \emph {et~al.}(1990)\citenamefont {Micnas},
  \citenamefont {Ranninger},\ and\ \citenamefont {Robaszkiewicz}}]{Micnas1990}%
  \BibitemOpen
  \bibfield  {author} {\bibinfo {author} {\bibfnamefont {R.}~\bibnamefont
  {Micnas}}, \bibinfo {author} {\bibfnamefont {J.}~\bibnamefont {Ranninger}},\
  and\ \bibinfo {author} {\bibfnamefont {S.}~\bibnamefont {Robaszkiewicz}},\
  }\bibfield  {title} {\bibinfo {title} {Superconductivity in narrow-band
  systems with local nonretarded attractive interactions},\ }\href
  {https://doi.org/10.1103/RevModPhys.62.113} {\bibfield  {journal} {\bibinfo
  {journal} {Rev. Mod. Phys.}\ }\textbf {\bibinfo {volume} {62}},\ \bibinfo
  {pages} {113} (\bibinfo {year} {1990})}\BibitemShut {NoStop}%
\bibitem [{\citenamefont {Esterlis}\ \emph {et~al.}(2018)\citenamefont
  {Esterlis}, \citenamefont {Nosarzewski}, \citenamefont {Huang}, \citenamefont
  {Moritz}, \citenamefont {Devereaux}, \citenamefont {Scalapino},\ and\
  \citenamefont {Kivelson}}]{Esterlis2018}%
  \BibitemOpen
  \bibfield  {author} {\bibinfo {author} {\bibfnamefont {I.}~\bibnamefont
  {Esterlis}}, \bibinfo {author} {\bibfnamefont {B.}~\bibnamefont
  {Nosarzewski}}, \bibinfo {author} {\bibfnamefont {E.~W.}\ \bibnamefont
  {Huang}}, \bibinfo {author} {\bibfnamefont {B.}~\bibnamefont {Moritz}},
  \bibinfo {author} {\bibfnamefont {T.~P.}\ \bibnamefont {Devereaux}}, \bibinfo
  {author} {\bibfnamefont {D.~J.}\ \bibnamefont {Scalapino}},\ and\ \bibinfo
  {author} {\bibfnamefont {S.~A.}\ \bibnamefont {Kivelson}},\ }\bibfield
  {title} {\bibinfo {title} {Breakdown of the {M}igdal-{E}liashberg theory: A
  determinant quantum {M}onte {C}arlo study},\ }\href
  {https://doi.org/10.1103/PhysRevB.97.140501} {\bibfield  {journal} {\bibinfo
  {journal} {Phys. Rev. B}\ }\textbf {\bibinfo {volume} {97}},\ \bibinfo
  {pages} {140501(R)} (\bibinfo {year} {2018})},\ \Eprint
  {https://arxiv.org/abs/1711.01493} {arXiv:1711.01493} \BibitemShut {NoStop}%
\bibitem [{\citenamefont {Esterlis}\ \emph {et~al.}(2019)\citenamefont
  {Esterlis}, \citenamefont {Kivelson},\ and\ \citenamefont
  {Scalapino}}]{Esterlis2019}%
  \BibitemOpen
  \bibfield  {author} {\bibinfo {author} {\bibfnamefont {I.}~\bibnamefont
  {Esterlis}}, \bibinfo {author} {\bibfnamefont {S.~A.}\ \bibnamefont
  {Kivelson}},\ and\ \bibinfo {author} {\bibfnamefont {D.~J.}\ \bibnamefont
  {Scalapino}},\ }\bibfield  {title} {\bibinfo {title} {Pseudogap crossover in
  the electron-phonon system},\ }\href
  {https://doi.org/10.1103/PhysRevB.99.174516} {\bibfield  {journal} {\bibinfo
  {journal} {Phys. Rev. B}\ }\textbf {\bibinfo {volume} {99}},\ \bibinfo
  {pages} {174516} (\bibinfo {year} {2019})},\ \Eprint
  {https://arxiv.org/abs/1811.10622} {arXiv:1811.10622} \BibitemShut {NoStop}%
\bibitem [{\citenamefont {Chubukov}\ \emph {et~al.}(2020)\citenamefont
  {Chubukov}, \citenamefont {Abanov}, \citenamefont {Esterlis},\ and\
  \citenamefont {Kivelson}}]{ChubukovAbanovEsterlisKivelson2020}%
  \BibitemOpen
  \bibfield  {author} {\bibinfo {author} {\bibfnamefont {A.~V.}\ \bibnamefont
  {Chubukov}}, \bibinfo {author} {\bibfnamefont {A.}~\bibnamefont {Abanov}},
  \bibinfo {author} {\bibfnamefont {I.}~\bibnamefont {Esterlis}},\ and\
  \bibinfo {author} {\bibfnamefont {S.~A.}\ \bibnamefont {Kivelson}},\
  }\bibfield  {title} {\bibinfo {title} {Eliashberg theory of phonon-mediated
  superconductivity: {W}hen it is valid and how it breaks down},\ }\href
  {https://doi.org/10.1016/j.aop.2020.168190} {\bibfield  {journal} {\bibinfo
  {journal} {Ann. Phys. (N.Y.)}\ }\textbf {\bibinfo {volume} {417}},\ \bibinfo
  {pages} {168190} (\bibinfo {year} {2020})}\BibitemShut {NoStop}%
\bibitem [{\citenamefont {Prokof'ev}\ \emph {et~al.}(2026)\citenamefont
  {Prokof'ev}, \citenamefont {Esterlis}, \citenamefont {Abanov},\ and\
  \citenamefont {Chubukov}}]{Prokofev2026}%
  \BibitemOpen
  \bibfield  {author} {\bibinfo {author} {\bibfnamefont {N.}~\bibnamefont
  {Prokof'ev}}, \bibinfo {author} {\bibfnamefont {I.}~\bibnamefont {Esterlis}},
  \bibinfo {author} {\bibfnamefont {A.}~\bibnamefont {Abanov}},\ and\ \bibinfo
  {author} {\bibfnamefont {A.}~\bibnamefont {Chubukov}},\ }\bibfield  {title}
  {\bibinfo {title} {Limits of validity for {M}igdal-{E}liashberg theory: role
  of polarons and bipolarons},\ }\href {https://doi.org/10.1103/zd4s-cgnj}
  {\bibfield  {journal} {\bibinfo  {journal} {Phys. Rev. Lett.}\ }\textbf
  {\bibinfo {volume} {137}},\ \bibinfo {pages} {096501} (\bibinfo {year}
  {2026})},\ \Eprint {https://arxiv.org/abs/2604.14293} {arXiv:2604.14293}
  \BibitemShut {NoStop}%
\bibitem [{\citenamefont {Chubukov}\ \emph {et~al.}(2026)\citenamefont
  {Chubukov}, \citenamefont {Esterlis}, \citenamefont {Abanov},\ and\
  \citenamefont {Prokof'ev}}]{Chubukov2026PRB}%
  \BibitemOpen
  \bibfield  {author} {\bibinfo {author} {\bibfnamefont {A.}~\bibnamefont
  {Chubukov}}, \bibinfo {author} {\bibfnamefont {I.}~\bibnamefont {Esterlis}},
  \bibinfo {author} {\bibfnamefont {A.}~\bibnamefont {Abanov}},\ and\ \bibinfo
  {author} {\bibfnamefont {N.}~\bibnamefont {Prokof'ev}},\ }\bibfield  {title}
  {\bibinfo {title} {Breakdown of the {M}igdal-{E}liashberg theory for
  electron-phonon systems: {R}ole of polarons and bipolarons},\ }\href
  {https://doi.org/10.1103/vcp5-qdfk} {\bibfield  {journal} {\bibinfo
  {journal} {Phys. Rev. B}\ }\textbf {\bibinfo {volume} {114}},\ \bibinfo
  {pages} {185127} (\bibinfo {year} {2026})},\ \Eprint
  {https://arxiv.org/abs/2604.14294} {arXiv:2604.14294} \BibitemShut {NoStop}%
\bibitem [{\citenamefont {Senthil}\ \emph {et~al.}(2003)\citenamefont
  {Senthil}, \citenamefont {Sachdev},\ and\ \citenamefont {Vojta}}]{SSV2003}%
  \BibitemOpen
  \bibfield  {author} {\bibinfo {author} {\bibfnamefont {T.}~\bibnamefont
  {Senthil}}, \bibinfo {author} {\bibfnamefont {S.}~\bibnamefont {Sachdev}},\
  and\ \bibinfo {author} {\bibfnamefont {M.}~\bibnamefont {Vojta}},\ }\bibfield
   {title} {\bibinfo {title} {Fractionalized {F}ermi liquids},\ }\href
  {https://doi.org/10.1103/PhysRevLett.90.216403} {\bibfield  {journal}
  {\bibinfo  {journal} {Phys. Rev. Lett.}\ }\textbf {\bibinfo {volume} {90}},\
  \bibinfo {pages} {216403} (\bibinfo {year} {2003})},\ \Eprint
  {https://arxiv.org/abs/cond-mat/0209144} {arXiv:cond-mat/0209144}
  \BibitemShut {NoStop}%
\bibitem [{\citenamefont {Senthil}\ \emph {et~al.}(2004)\citenamefont
  {Senthil}, \citenamefont {Vojta},\ and\ \citenamefont {Sachdev}}]{SVS2004}%
  \BibitemOpen
  \bibfield  {author} {\bibinfo {author} {\bibfnamefont {T.}~\bibnamefont
  {Senthil}}, \bibinfo {author} {\bibfnamefont {M.}~\bibnamefont {Vojta}},\
  and\ \bibinfo {author} {\bibfnamefont {S.}~\bibnamefont {Sachdev}},\
  }\bibfield  {title} {\bibinfo {title} {Weak magnetism and non-{F}ermi liquids
  near heavy-fermion critical points},\ }\href
  {https://doi.org/10.1103/PhysRevB.69.035111} {\bibfield  {journal} {\bibinfo
  {journal} {Phys. Rev. B}\ }\textbf {\bibinfo {volume} {69}},\ \bibinfo
  {pages} {035111} (\bibinfo {year} {2004})},\ \Eprint
  {https://arxiv.org/abs/cond-mat/0305193} {arXiv:cond-mat/0305193}
  \BibitemShut {NoStop}%
\bibitem [{\citenamefont {Sachdev}(2026)}]{Sachdev2026}%
  \BibitemOpen
  \bibfield  {author} {\bibinfo {author} {\bibfnamefont {S.}~\bibnamefont
  {Sachdev}},\ }\href@noop {} {\bibinfo {title} {Constraints on the volume
  enclosed by {F}ermi surfaces}} (\bibinfo {year} {2026}),\ \bibinfo {note}
  {review for the Special Centenary Issue of the Indian Journal of Physics},\
  \Eprint {https://arxiv.org/abs/2611.21720} {arXiv:2611.21720
  [cond-mat.str-el]} \BibitemShut {NoStop}%
\bibitem [{\citenamefont {Luttinger}(1960)}]{Luttinger1960}%
  \BibitemOpen
  \bibfield  {author} {\bibinfo {author} {\bibfnamefont {J.~M.}\ \bibnamefont
  {Luttinger}},\ }\bibfield  {title} {\bibinfo {title} {Fermi surface and some
  simple equilibrium properties of a system of interacting fermions},\ }\href
  {https://doi.org/10.1103/PhysRev.119.1153} {\bibfield  {journal} {\bibinfo
  {journal} {Phys. Rev.}\ }\textbf {\bibinfo {volume} {119}},\ \bibinfo {pages}
  {1153} (\bibinfo {year} {1960})}\BibitemShut {NoStop}%
\bibitem [{\citenamefont {Luttinger}\ and\ \citenamefont
  {Ward}(1960)}]{LuttingerWard1960}%
  \BibitemOpen
  \bibfield  {author} {\bibinfo {author} {\bibfnamefont {J.~M.}\ \bibnamefont
  {Luttinger}}\ and\ \bibinfo {author} {\bibfnamefont {J.~C.}\ \bibnamefont
  {Ward}},\ }\bibfield  {title} {\bibinfo {title} {Ground-state energy of a
  many-fermion system. {II}},\ }\href
  {https://doi.org/10.1103/PhysRev.118.1417} {\bibfield  {journal} {\bibinfo
  {journal} {Phys. Rev.}\ }\textbf {\bibinfo {volume} {118}},\ \bibinfo {pages}
  {1417} (\bibinfo {year} {1960})}\BibitemShut {NoStop}%
\bibitem [{\citenamefont {Oshikawa}(2000{\natexlab{a}})}]{Oshikawa2000}%
  \BibitemOpen
  \bibfield  {author} {\bibinfo {author} {\bibfnamefont {M.}~\bibnamefont
  {Oshikawa}},\ }\bibfield  {title} {\bibinfo {title} {Topological approach to
  {L}uttinger's theorem and the {F}ermi surface of a {K}ondo lattice},\ }\href
  {https://doi.org/10.1103/PhysRevLett.84.3370} {\bibfield  {journal} {\bibinfo
   {journal} {Phys. Rev. Lett.}\ }\textbf {\bibinfo {volume} {84}},\ \bibinfo
  {pages} {3370} (\bibinfo {year} {2000}{\natexlab{a}})},\ \Eprint
  {https://arxiv.org/abs/cond-mat/0002392} {arXiv:cond-mat/0002392}
  \BibitemShut {NoStop}%
\bibitem [{\citenamefont {Yamanaka}\ \emph {et~al.}(1997)\citenamefont
  {Yamanaka}, \citenamefont {Oshikawa},\ and\ \citenamefont
  {Affleck}}]{YamanakaOshikawaAffleck1997}%
  \BibitemOpen
  \bibfield  {author} {\bibinfo {author} {\bibfnamefont {M.}~\bibnamefont
  {Yamanaka}}, \bibinfo {author} {\bibfnamefont {M.}~\bibnamefont {Oshikawa}},\
  and\ \bibinfo {author} {\bibfnamefont {I.}~\bibnamefont {Affleck}},\
  }\bibfield  {title} {\bibinfo {title} {Nonperturbative approach to
  {L}uttinger's theorem in one dimension},\ }\href
  {https://doi.org/10.1103/PhysRevLett.79.1110} {\bibfield  {journal} {\bibinfo
   {journal} {Phys. Rev. Lett.}\ }\textbf {\bibinfo {volume} {79}},\ \bibinfo
  {pages} {1110} (\bibinfo {year} {1997})}\BibitemShut {NoStop}%
\bibitem [{\citenamefont {Lieb}\ \emph {et~al.}(1961)\citenamefont {Lieb},
  \citenamefont {Schultz},\ and\ \citenamefont {Mattis}}]{LSM1961}%
  \BibitemOpen
  \bibfield  {author} {\bibinfo {author} {\bibfnamefont {E.}~\bibnamefont
  {Lieb}}, \bibinfo {author} {\bibfnamefont {T.}~\bibnamefont {Schultz}},\ and\
  \bibinfo {author} {\bibfnamefont {D.}~\bibnamefont {Mattis}},\ }\bibfield
  {title} {\bibinfo {title} {Two soluble models of an antiferromagnetic
  chain},\ }\href {https://doi.org/10.1016/0003-4916(61)90115-4} {\bibfield
  {journal} {\bibinfo  {journal} {Ann. Phys. (N.Y.)}\ }\textbf {\bibinfo
  {volume} {16}},\ \bibinfo {pages} {407} (\bibinfo {year} {1961})}\BibitemShut
  {NoStop}%
\bibitem [{\citenamefont {Oshikawa}(2000{\natexlab{b}})}]{Oshikawa2000b}%
  \BibitemOpen
  \bibfield  {author} {\bibinfo {author} {\bibfnamefont {M.}~\bibnamefont
  {Oshikawa}},\ }\bibfield  {title} {\bibinfo {title} {Commensurability,
  excitation gap, and topology in quantum many-particle systems on a periodic
  lattice},\ }\href {https://doi.org/10.1103/PhysRevLett.84.1535} {\bibfield
  {journal} {\bibinfo  {journal} {Phys. Rev. Lett.}\ }\textbf {\bibinfo
  {volume} {84}},\ \bibinfo {pages} {1535} (\bibinfo {year}
  {2000}{\natexlab{b}})},\ \Eprint {https://arxiv.org/abs/cond-mat/9911137}
  {arXiv:cond-mat/9911137} \BibitemShut {NoStop}%
\bibitem [{\citenamefont {Hastings}(2004)}]{Hastings2004}%
  \BibitemOpen
  \bibfield  {author} {\bibinfo {author} {\bibfnamefont {M.~B.}\ \bibnamefont
  {Hastings}},\ }\bibfield  {title} {\bibinfo {title}
  {{L}ieb-{S}chultz-{M}attis in higher dimensions},\ }\href
  {https://doi.org/10.1103/PhysRevB.69.104431} {\bibfield  {journal} {\bibinfo
  {journal} {Phys. Rev. B}\ }\textbf {\bibinfo {volume} {69}},\ \bibinfo
  {pages} {104431} (\bibinfo {year} {2004})},\ \Eprint
  {https://arxiv.org/abs/cond-mat/0305505} {arXiv:cond-mat/0305505}
  \BibitemShut {NoStop}%
\bibitem [{\citenamefont {Paramekanti}\ and\ \citenamefont
  {Vishwanath}(2004)}]{ParamekantiVishwanath2004}%
  \BibitemOpen
  \bibfield  {author} {\bibinfo {author} {\bibfnamefont {A.}~\bibnamefont
  {Paramekanti}}\ and\ \bibinfo {author} {\bibfnamefont {A.}~\bibnamefont
  {Vishwanath}},\ }\bibfield  {title} {\bibinfo {title} {Extending
  {L}uttinger's theorem to {$Z_2$} fractionalized phases of matter},\ }\href
  {https://doi.org/10.1103/PhysRevB.70.245118} {\bibfield  {journal} {\bibinfo
  {journal} {Phys. Rev. B}\ }\textbf {\bibinfo {volume} {70}},\ \bibinfo
  {pages} {245118} (\bibinfo {year} {2004})},\ \Eprint
  {https://arxiv.org/abs/cond-mat/0406619} {arXiv:cond-mat/0406619}
  \BibitemShut {NoStop}%
\bibitem [{\citenamefont {Else}\ \emph {et~al.}(2021)\citenamefont {Else},
  \citenamefont {Thorngren},\ and\ \citenamefont
  {Senthil}}]{ElseThorngrenSenthil2021}%
  \BibitemOpen
  \bibfield  {author} {\bibinfo {author} {\bibfnamefont {D.~V.}\ \bibnamefont
  {Else}}, \bibinfo {author} {\bibfnamefont {R.}~\bibnamefont {Thorngren}},\
  and\ \bibinfo {author} {\bibfnamefont {T.}~\bibnamefont {Senthil}},\
  }\bibfield  {title} {\bibinfo {title} {Non-{F}ermi liquids as ersatz {F}ermi
  liquids: general constraints on compressible metals},\ }\href
  {https://doi.org/10.1103/PhysRevX.11.021005} {\bibfield  {journal} {\bibinfo
  {journal} {Phys. Rev. X}\ }\textbf {\bibinfo {volume} {11}},\ \bibinfo
  {pages} {021005} (\bibinfo {year} {2021})},\ \Eprint
  {https://arxiv.org/abs/2007.07896} {arXiv:2007.07896} \BibitemShut {NoStop}%
\bibitem [{\citenamefont {Millis}\ \emph {et~al.}(1996)\citenamefont {Millis},
  \citenamefont {Mueller},\ and\ \citenamefont
  {Shraiman}}]{MillisMuellerShraiman1996}%
  \BibitemOpen
  \bibfield  {author} {\bibinfo {author} {\bibfnamefont {A.~J.}\ \bibnamefont
  {Millis}}, \bibinfo {author} {\bibfnamefont {R.}~\bibnamefont {Mueller}},\
  and\ \bibinfo {author} {\bibfnamefont {B.~I.}\ \bibnamefont {Shraiman}},\
  }\bibfield  {title} {\bibinfo {title} {Fermi-liquid-to-polaron crossover.
  {I}. {G}eneral results},\ }\href {https://doi.org/10.1103/PhysRevB.54.5389}
  {\bibfield  {journal} {\bibinfo  {journal} {Phys. Rev. B}\ }\textbf {\bibinfo
  {volume} {54}},\ \bibinfo {pages} {5389} (\bibinfo {year} {1996})},\ \Eprint
  {https://arxiv.org/abs/cond-mat/9602154} {arXiv:cond-mat/9602154}
  \BibitemShut {NoStop}%
\bibitem [{\citenamefont {Alexandrov}(2001)}]{Alexandrov2001}%
  \BibitemOpen
  \bibfield  {author} {\bibinfo {author} {\bibfnamefont {A.~S.}\ \bibnamefont
  {Alexandrov}},\ }\bibfield  {title} {\bibinfo {title} {Breakdown of the
  {M}igdal-{E}liashberg theory in the strong-coupling adiabatic regime},\
  }\href {https://doi.org/10.1209/epl/i2001-00492-x} {\bibfield  {journal}
  {\bibinfo  {journal} {Europhys. Lett.}\ }\textbf {\bibinfo {volume} {56}},\
  \bibinfo {pages} {92} (\bibinfo {year} {2001})}\BibitemShut {NoStop}%
\bibitem [{\citenamefont {Sekhar}\ \emph {et~al.}(2004)\citenamefont {Sekhar},
  \citenamefont {Kumar},\ and\ \citenamefont {Majumdar}}]{Sekhar2004}%
  \BibitemOpen
  \bibfield  {author} {\bibinfo {author} {\bibfnamefont {B.~P.}\ \bibnamefont
  {Sekhar}}, \bibinfo {author} {\bibfnamefont {S.}~\bibnamefont {Kumar}},\ and\
  \bibinfo {author} {\bibfnamefont {P.}~\bibnamefont {Majumdar}},\ }\bibfield
  {title} {\bibinfo {title} {The many electron ground state of the adiabatic
  {H}olstein model in two and three dimensions},\ }\href
  {https://doi.org/10.1209/epl/i2004-10226-2} {\bibfield  {journal} {\bibinfo
  {journal} {Europhys. Lett.}\ }\textbf {\bibinfo {volume} {68}},\ \bibinfo
  {pages} {564} (\bibinfo {year} {2004})},\ \Eprint
  {https://arxiv.org/abs/cond-mat/0406083} {arXiv:cond-mat/0406083}
  \BibitemShut {NoStop}%
\bibitem [{\citenamefont {Bhattacharyya}\ \emph {et~al.}(2020)\citenamefont
  {Bhattacharyya}, \citenamefont {Pradhan},\ and\ \citenamefont
  {Majumdar}}]{Bhattacharyya2020}%
  \BibitemOpen
  \bibfield  {author} {\bibinfo {author} {\bibfnamefont {S.}~\bibnamefont
  {Bhattacharyya}}, \bibinfo {author} {\bibfnamefont {S.}~\bibnamefont
  {Pradhan}},\ and\ \bibinfo {author} {\bibfnamefont {P.}~\bibnamefont
  {Majumdar}},\ }\href@noop {} {\bibinfo {title} {Thermal dynamics of lattice
  modes near a polaronic crossover: from the dilute polaron limit to a charge
  ordered state}} (\bibinfo {year} {2020}),\ \Eprint
  {https://arxiv.org/abs/1711.08749} {arXiv:1711.08749} \BibitemShut {NoStop}%
\bibitem [{\citenamefont {Murthy}\ \emph {et~al.}(2023)\citenamefont {Murthy},
  \citenamefont {Pandey}, \citenamefont {Esterlis},\ and\ \citenamefont
  {Kivelson}}]{Murthy2023}%
  \BibitemOpen
  \bibfield  {author} {\bibinfo {author} {\bibfnamefont {C.}~\bibnamefont
  {Murthy}}, \bibinfo {author} {\bibfnamefont {A.}~\bibnamefont {Pandey}},
  \bibinfo {author} {\bibfnamefont {I.}~\bibnamefont {Esterlis}},\ and\
  \bibinfo {author} {\bibfnamefont {S.~A.}\ \bibnamefont {Kivelson}},\
  }\bibfield  {title} {\bibinfo {title} {A stability bound on the {$T$}-linear
  resistivity of conventional metals},\ }\href
  {https://doi.org/10.1073/pnas.2216241120} {\bibfield  {journal} {\bibinfo
  {journal} {Proc. Natl. Acad. Sci. U.S.A.}\ }\textbf {\bibinfo {volume}
  {120}},\ \bibinfo {pages} {e2216241120} (\bibinfo {year} {2023})},\ \Eprint
  {https://arxiv.org/abs/2112.06966} {arXiv:2112.06966} \BibitemShut {NoStop}%
\bibitem [{\citenamefont {Lemberger}(1992)}]{Lemberger1992}%
  \BibitemOpen
  \bibfield  {author} {\bibinfo {author} {\bibfnamefont {P.}~\bibnamefont
  {Lemberger}},\ }\bibfield  {title} {\bibinfo {title} {Segregation in the
  {F}alicov-{K}imball model},\ }\href
  {https://doi.org/10.1088/0305-4470/25/4/012} {\bibfield  {journal} {\bibinfo
  {journal} {J. Phys. A: Math. Gen.}\ }\textbf {\bibinfo {volume} {25}},\
  \bibinfo {pages} {715} (\bibinfo {year} {1992})}\BibitemShut {NoStop}%
\bibitem [{\citenamefont {Freericks}\ \emph
  {et~al.}(2002{\natexlab{a}})\citenamefont {Freericks}, \citenamefont {Lieb},\
  and\ \citenamefont {Ueltschi}}]{FreericksLiebUeltschi2002}%
  \BibitemOpen
  \bibfield  {author} {\bibinfo {author} {\bibfnamefont {J.~K.}\ \bibnamefont
  {Freericks}}, \bibinfo {author} {\bibfnamefont {E.~H.}\ \bibnamefont
  {Lieb}},\ and\ \bibinfo {author} {\bibfnamefont {D.}~\bibnamefont
  {Ueltschi}},\ }\bibfield  {title} {\bibinfo {title} {Segregation in the
  {F}alicov-{K}imball model},\ }\href {https://doi.org/10.1007/s002200200632}
  {\bibfield  {journal} {\bibinfo  {journal} {Commun. Math. Phys.}\ }\textbf
  {\bibinfo {volume} {227}},\ \bibinfo {pages} {243} (\bibinfo {year}
  {2002}{\natexlab{a}})},\ \Eprint {https://arxiv.org/abs/math-ph/0107003}
  {arXiv:math-ph/0107003} \BibitemShut {NoStop}%
\bibitem [{\citenamefont {Freericks}\ \emph
  {et~al.}(2002{\natexlab{b}})\citenamefont {Freericks}, \citenamefont {Lieb},\
  and\ \citenamefont {Ueltschi}}]{FreericksLiebUeltschi2002PRL}%
  \BibitemOpen
  \bibfield  {author} {\bibinfo {author} {\bibfnamefont {J.~K.}\ \bibnamefont
  {Freericks}}, \bibinfo {author} {\bibfnamefont {E.~H.}\ \bibnamefont
  {Lieb}},\ and\ \bibinfo {author} {\bibfnamefont {D.}~\bibnamefont
  {Ueltschi}},\ }\bibfield  {title} {\bibinfo {title} {Phase separation due to
  quantum mechanical correlations},\ }\href
  {https://doi.org/10.1103/PhysRevLett.88.106401} {\bibfield  {journal}
  {\bibinfo  {journal} {Phys. Rev. Lett.}\ }\textbf {\bibinfo {volume} {88}},\
  \bibinfo {pages} {106401} (\bibinfo {year} {2002}{\natexlab{b}})},\ \Eprint
  {https://arxiv.org/abs/cond-mat/0110251} {arXiv:cond-mat/0110251}
  \BibitemShut {NoStop}%
\bibitem [{\citenamefont {Batrouni}\ and\ \citenamefont
  {Scalettar}(2000)}]{BatrouniScalettar2000}%
  \BibitemOpen
  \bibfield  {author} {\bibinfo {author} {\bibfnamefont {G.~G.}\ \bibnamefont
  {Batrouni}}\ and\ \bibinfo {author} {\bibfnamefont {R.~T.}\ \bibnamefont
  {Scalettar}},\ }\bibfield  {title} {\bibinfo {title} {Phase separation in
  supersolids},\ }\href {https://doi.org/10.1103/PhysRevLett.84.1599}
  {\bibfield  {journal} {\bibinfo  {journal} {Phys. Rev. Lett.}\ }\textbf
  {\bibinfo {volume} {84}},\ \bibinfo {pages} {1599} (\bibinfo {year}
  {2000})},\ \Eprint {https://arxiv.org/abs/cond-mat/9909198}
  {arXiv:cond-mat/9909198} \BibitemShut {NoStop}%
\bibitem [{\citenamefont {H{\'e}bert}\ \emph {et~al.}(2001)\citenamefont
  {H{\'e}bert}, \citenamefont {Batrouni}, \citenamefont {Scalettar},
  \citenamefont {Schmid}, \citenamefont {Troyer},\ and\ \citenamefont
  {Dorneich}}]{Hebert2001}%
  \BibitemOpen
  \bibfield  {author} {\bibinfo {author} {\bibfnamefont {F.}~\bibnamefont
  {H{\'e}bert}}, \bibinfo {author} {\bibfnamefont {G.~G.}\ \bibnamefont
  {Batrouni}}, \bibinfo {author} {\bibfnamefont {R.~T.}\ \bibnamefont
  {Scalettar}}, \bibinfo {author} {\bibfnamefont {G.}~\bibnamefont {Schmid}},
  \bibinfo {author} {\bibfnamefont {M.}~\bibnamefont {Troyer}},\ and\ \bibinfo
  {author} {\bibfnamefont {A.}~\bibnamefont {Dorneich}},\ }\bibfield  {title}
  {\bibinfo {title} {Quantum phase transitions in the two-dimensional hardcore
  boson model},\ }\href {https://doi.org/10.1103/PhysRevB.65.014513} {\bibfield
   {journal} {\bibinfo  {journal} {Phys. Rev. B}\ }\textbf {\bibinfo {volume}
  {65}},\ \bibinfo {pages} {014513} (\bibinfo {year} {2001})},\ \Eprint
  {https://arxiv.org/abs/cond-mat/0105450} {arXiv:cond-mat/0105450}
  \BibitemShut {NoStop}%
\bibitem [{\citenamefont {Nosarzewski}\ \emph {et~al.}(2021)\citenamefont
  {Nosarzewski}, \citenamefont {Huang}, \citenamefont {Dee}, \citenamefont
  {Esterlis}, \citenamefont {Moritz}, \citenamefont {Kivelson}, \citenamefont
  {Johnston},\ and\ \citenamefont {Devereaux}}]{Nosarzewski2021}%
  \BibitemOpen
  \bibfield  {author} {\bibinfo {author} {\bibfnamefont {B.}~\bibnamefont
  {Nosarzewski}}, \bibinfo {author} {\bibfnamefont {E.~W.}\ \bibnamefont
  {Huang}}, \bibinfo {author} {\bibfnamefont {P.~M.}\ \bibnamefont {Dee}},
  \bibinfo {author} {\bibfnamefont {I.}~\bibnamefont {Esterlis}}, \bibinfo
  {author} {\bibfnamefont {B.}~\bibnamefont {Moritz}}, \bibinfo {author}
  {\bibfnamefont {S.~A.}\ \bibnamefont {Kivelson}}, \bibinfo {author}
  {\bibfnamefont {S.}~\bibnamefont {Johnston}},\ and\ \bibinfo {author}
  {\bibfnamefont {T.~P.}\ \bibnamefont {Devereaux}},\ }\bibfield  {title}
  {\bibinfo {title} {Superconductivity, charge density waves, and bipolarons in
  the {H}olstein model},\ }\href {https://doi.org/10.1103/PhysRevB.103.235156}
  {\bibfield  {journal} {\bibinfo  {journal} {Phys. Rev. B}\ }\textbf {\bibinfo
  {volume} {103}},\ \bibinfo {pages} {235156} (\bibinfo {year} {2021})},\
  \Eprint {https://arxiv.org/abs/2103.09242} {arXiv:2103.09242} \BibitemShut
  {NoStop}%
\bibitem [{\citenamefont {Hohenadler}\ and\ \citenamefont
  {Batrouni}(2019)}]{HohenadlerBatrouni2019}%
  \BibitemOpen
  \bibfield  {author} {\bibinfo {author} {\bibfnamefont {M.}~\bibnamefont
  {Hohenadler}}\ and\ \bibinfo {author} {\bibfnamefont {G.~G.}\ \bibnamefont
  {Batrouni}},\ }\bibfield  {title} {\bibinfo {title} {Dominant charge density
  wave correlations in the {H}olstein model on the half-filled square
  lattice},\ }\href {https://doi.org/10.1103/PhysRevB.100.165114} {\bibfield
  {journal} {\bibinfo  {journal} {Phys. Rev. B}\ }\textbf {\bibinfo {volume}
  {100}},\ \bibinfo {pages} {165114} (\bibinfo {year} {2019})},\ \Eprint
  {https://arxiv.org/abs/1907.10866} {arXiv:1907.10866} \BibitemShut {NoStop}%
\bibitem [{\citenamefont {Bradley}\ \emph {et~al.}(2021)\citenamefont
  {Bradley}, \citenamefont {Batrouni},\ and\ \citenamefont
  {Scalettar}}]{Bradley2021}%
  \BibitemOpen
  \bibfield  {author} {\bibinfo {author} {\bibfnamefont {O.}~\bibnamefont
  {Bradley}}, \bibinfo {author} {\bibfnamefont {G.~G.}\ \bibnamefont
  {Batrouni}},\ and\ \bibinfo {author} {\bibfnamefont {R.~T.}\ \bibnamefont
  {Scalettar}},\ }\bibfield  {title} {\bibinfo {title} {Superconductivity and
  charge density wave order in the two-dimensional {H}olstein model},\ }\href
  {https://doi.org/10.1103/PhysRevB.103.235104} {\bibfield  {journal} {\bibinfo
   {journal} {Phys. Rev. B}\ }\textbf {\bibinfo {volume} {103}},\ \bibinfo
  {pages} {235104} (\bibinfo {year} {2021})},\ \Eprint
  {https://arxiv.org/abs/2011.11703} {arXiv:2011.11703} \BibitemShut {NoStop}%
\bibitem [{\citenamefont {Neuhaus}\ \emph {et~al.}(2026)\citenamefont
  {Neuhaus}, \citenamefont {Cohen-Stead}, \citenamefont {Mannella},\ and\
  \citenamefont {Johnston}}]{Neuhaus2026}%
  \BibitemOpen
  \bibfield  {author} {\bibinfo {author} {\bibfnamefont {J.}~\bibnamefont
  {Neuhaus}}, \bibinfo {author} {\bibfnamefont {B.}~\bibnamefont
  {Cohen-Stead}}, \bibinfo {author} {\bibfnamefont {N.}~\bibnamefont
  {Mannella}},\ and\ \bibinfo {author} {\bibfnamefont {S.}~\bibnamefont
  {Johnston}},\ }\bibfield  {title} {\bibinfo {title} {Determinant quantum
  {M}onte {C}arlo study of the spectral and conductive properties of the
  two-dimensional {H}olstein model},\ }\bibfield  {journal} {\bibinfo
  {journal} {Phys. Rev. B}\ }\href {https://doi.org/10.1103/78tz-s8ry}
  {10.1103/78tz-s8ry} (\bibinfo {year} {2026}),\ \Eprint
  {https://arxiv.org/abs/2608.23379} {arXiv:2608.23379} \BibitemShut {NoStop}%
\bibitem [{\citenamefont {Abanov}\ and\ \citenamefont
  {Chubukov}(2026)}]{AbanovChubukov2026}%
  \BibitemOpen
  \bibfield  {author} {\bibinfo {author} {\bibfnamefont {A.}~\bibnamefont
  {Abanov}}\ and\ \bibinfo {author} {\bibfnamefont {A.}~\bibnamefont
  {Chubukov}},\ }\bibfield  {title} {\bibinfo {title} {A pole in the
  self-energy does not always imply a violation of the {L}uttinger theorem},\
  }\href {https://doi.org/10.1103/vqv2-hrfg} {\bibfield  {journal} {\bibinfo
  {journal} {Phys. Rev. B}\ }\textbf {\bibinfo {volume} {114}},\ \bibinfo
  {pages} {365109} (\bibinfo {year} {2026})},\ \Eprint
  {https://arxiv.org/abs/2610.04663} {arXiv:2610.04663} \BibitemShut {NoStop}%
\bibitem [{\citenamefont {Koller}\ \emph {et~al.}(2005)\citenamefont {Koller},
  \citenamefont {Hewson},\ and\ \citenamefont {Edwards}}]{Koller2005}%
  \BibitemOpen
  \bibfield  {author} {\bibinfo {author} {\bibfnamefont {W.}~\bibnamefont
  {Koller}}, \bibinfo {author} {\bibfnamefont {A.~C.}\ \bibnamefont {Hewson}},\
  and\ \bibinfo {author} {\bibfnamefont {D.~M.}\ \bibnamefont {Edwards}},\
  }\bibfield  {title} {\bibinfo {title} {Polaronic quasiparticles in a strongly
  correlated electron band},\ }\href
  {https://doi.org/10.1103/PhysRevLett.95.256401} {\bibfield  {journal}
  {\bibinfo  {journal} {Phys. Rev. Lett.}\ }\textbf {\bibinfo {volume} {95}},\
  \bibinfo {pages} {256401} (\bibinfo {year} {2005})},\ \Eprint
  {https://arxiv.org/abs/cond-mat/0508463} {arXiv:cond-mat/0508463}
  \BibitemShut {NoStop}%
\bibitem [{\citenamefont {Seki}\ and\ \citenamefont
  {Yunoki}(2017)}]{SekiYunoki2017}%
  \BibitemOpen
  \bibfield  {author} {\bibinfo {author} {\bibfnamefont {K.}~\bibnamefont
  {Seki}}\ and\ \bibinfo {author} {\bibfnamefont {S.}~\bibnamefont {Yunoki}},\
  }\bibfield  {title} {\bibinfo {title} {Topological interpretation of the
  {L}uttinger theorem},\ }\href {https://doi.org/10.1103/PhysRevB.96.085124}
  {\bibfield  {journal} {\bibinfo  {journal} {Phys. Rev. B}\ }\textbf {\bibinfo
  {volume} {96}},\ \bibinfo {pages} {085124} (\bibinfo {year} {2017})},\
  \Eprint {https://arxiv.org/abs/1708.00986} {arXiv:1708.00986} \BibitemShut
  {NoStop}%
\bibitem [{\citenamefont {Sachdev}\ and\ \citenamefont
  {Yang}(2006)}]{SachdevYang2006}%
  \BibitemOpen
  \bibfield  {author} {\bibinfo {author} {\bibfnamefont {S.}~\bibnamefont
  {Sachdev}}\ and\ \bibinfo {author} {\bibfnamefont {K.}~\bibnamefont {Yang}},\
  }\bibfield  {title} {\bibinfo {title} {Fermi surfaces and {L}uttinger's
  theorem in paired fermion systems},\ }\href
  {https://doi.org/10.1103/PhysRevB.73.174504} {\bibfield  {journal} {\bibinfo
  {journal} {Phys. Rev. B}\ }\textbf {\bibinfo {volume} {73}},\ \bibinfo
  {pages} {174504} (\bibinfo {year} {2006})}\BibitemShut {NoStop}%
\bibitem [{\citenamefont {Hastings}(2005)}]{Hastings2005}%
  \BibitemOpen
  \bibfield  {author} {\bibinfo {author} {\bibfnamefont {M.~B.}\ \bibnamefont
  {Hastings}},\ }\bibfield  {title} {\bibinfo {title} {Sufficient conditions
  for topological order in insulators},\ }\href
  {https://doi.org/10.1209/epl/i2005-10046-x} {\bibfield  {journal} {\bibinfo
  {journal} {Europhys. Lett.}\ }\textbf {\bibinfo {volume} {70}},\ \bibinfo
  {pages} {824} (\bibinfo {year} {2005})}\BibitemShut {NoStop}%
\bibitem [{\citenamefont {Altshuler}\ \emph {et~al.}(1998)\citenamefont
  {Altshuler}, \citenamefont {Chubukov}, \citenamefont {Dashevskii},
  \citenamefont {Finkel'stein},\ and\ \citenamefont {Morr}}]{Altshuler1998}%
  \BibitemOpen
  \bibfield  {author} {\bibinfo {author} {\bibfnamefont {B.~L.}\ \bibnamefont
  {Altshuler}}, \bibinfo {author} {\bibfnamefont {A.~V.}\ \bibnamefont
  {Chubukov}}, \bibinfo {author} {\bibfnamefont {A.}~\bibnamefont
  {Dashevskii}}, \bibinfo {author} {\bibfnamefont {A.~M.}\ \bibnamefont
  {Finkel'stein}},\ and\ \bibinfo {author} {\bibfnamefont {D.~K.}\ \bibnamefont
  {Morr}},\ }\bibfield  {title} {\bibinfo {title} {Luttinger theorem for a
  spin-density-wave state},\ }\href {https://doi.org/10.1209/epl/i1998-00164-y}
  {\bibfield  {journal} {\bibinfo  {journal} {Europhys. Lett.}\ }\textbf
  {\bibinfo {volume} {41}},\ \bibinfo {pages} {401} (\bibinfo {year}
  {1998})}\BibitemShut {NoStop}%
\bibitem [{\citenamefont {Oshikawa}\ and\ \citenamefont
  {Senthil}(2006)}]{OshikawaSenthil2006}%
  \BibitemOpen
  \bibfield  {author} {\bibinfo {author} {\bibfnamefont {M.}~\bibnamefont
  {Oshikawa}}\ and\ \bibinfo {author} {\bibfnamefont {T.}~\bibnamefont
  {Senthil}},\ }\bibfield  {title} {\bibinfo {title} {Fractionalization,
  topological order, and quasiparticle statistics},\ }\href
  {https://doi.org/10.1103/PhysRevLett.96.060601} {\bibfield  {journal}
  {\bibinfo  {journal} {Phys. Rev. Lett.}\ }\textbf {\bibinfo {volume} {96}},\
  \bibinfo {pages} {060601} (\bibinfo {year} {2006})}\BibitemShut {NoStop}%
\bibitem [{\citenamefont {Kennedy}\ and\ \citenamefont
  {Lieb}(1986)}]{KennedyLieb1986}%
  \BibitemOpen
  \bibfield  {author} {\bibinfo {author} {\bibfnamefont {T.}~\bibnamefont
  {Kennedy}}\ and\ \bibinfo {author} {\bibfnamefont {E.~H.}\ \bibnamefont
  {Lieb}},\ }\bibfield  {title} {\bibinfo {title} {An itinerant electron model
  with crystalline or magnetic long range order},\ }\href
  {https://doi.org/10.1016/0378-4371(86)90188-3} {\bibfield  {journal}
  {\bibinfo  {journal} {Physica A}\ }\textbf {\bibinfo {volume} {138}},\
  \bibinfo {pages} {320} (\bibinfo {year} {1986})}\BibitemShut {NoStop}%
\bibitem [{\citenamefont {Watson}\ and\ \citenamefont
  {Lema{\'n}ski}(1995)}]{WatsonLemanski1995}%
  \BibitemOpen
  \bibfield  {author} {\bibinfo {author} {\bibfnamefont {G.~I.}\ \bibnamefont
  {Watson}}\ and\ \bibinfo {author} {\bibfnamefont {R.}~\bibnamefont
  {Lema{\'n}ski}},\ }\bibfield  {title} {\bibinfo {title} {The ground-state
  phase diagram of the two-dimensional {F}alicov-{K}imball model},\ }\href
  {https://doi.org/10.1088/0953-8984/7/49/016} {\bibfield  {journal} {\bibinfo
  {journal} {J. Phys.: Condens. Matter}\ }\textbf {\bibinfo {volume} {7}},\
  \bibinfo {pages} {9521} (\bibinfo {year} {1995})}\BibitemShut {NoStop}%
\bibitem [{\citenamefont {Freericks}\ and\ \citenamefont
  {Zlati{\'c}}(2003)}]{FreericksZlatic2003}%
  \BibitemOpen
  \bibfield  {author} {\bibinfo {author} {\bibfnamefont {J.~K.}\ \bibnamefont
  {Freericks}}\ and\ \bibinfo {author} {\bibfnamefont {V.}~\bibnamefont
  {Zlati{\'c}}},\ }\bibfield  {title} {\bibinfo {title} {Exact dynamical
  mean-field theory of the {F}alicov-{K}imball model},\ }\href
  {https://doi.org/10.1103/RevModPhys.75.1333} {\bibfield  {journal} {\bibinfo
  {journal} {Rev. Mod. Phys.}\ }\textbf {\bibinfo {volume} {75}},\ \bibinfo
  {pages} {1333} (\bibinfo {year} {2003})},\ \Eprint
  {https://arxiv.org/abs/cond-mat/0301188} {arXiv:cond-mat/0301188}
  \BibitemShut {NoStop}%
\bibitem [{\citenamefont {Lema{\'n}ski}\ \emph {et~al.}(2002)\citenamefont
  {Lema{\'n}ski}, \citenamefont {Freericks},\ and\ \citenamefont
  {Banach}}]{LemanskiFreericksBanach2002}%
  \BibitemOpen
  \bibfield  {author} {\bibinfo {author} {\bibfnamefont {R.}~\bibnamefont
  {Lema{\'n}ski}}, \bibinfo {author} {\bibfnamefont {J.~K.}\ \bibnamefont
  {Freericks}},\ and\ \bibinfo {author} {\bibfnamefont {G.}~\bibnamefont
  {Banach}},\ }\bibfield  {title} {\bibinfo {title} {Stripe phases in the
  two-dimensional {F}alicov-{K}imball model},\ }\href
  {https://doi.org/10.1103/PhysRevLett.89.196403} {\bibfield  {journal}
  {\bibinfo  {journal} {Phys. Rev. Lett.}\ }\textbf {\bibinfo {volume} {89}},\
  \bibinfo {pages} {196403} (\bibinfo {year} {2002})}\BibitemShut {NoStop}%
\bibitem [{\citenamefont {Banks}\ \emph {et~al.}(1973)\citenamefont {Banks},
  \citenamefont {Bender},\ and\ \citenamefont {Wu}}]{BanksBenderWu1973}%
  \BibitemOpen
  \bibfield  {author} {\bibinfo {author} {\bibfnamefont {T.}~\bibnamefont
  {Banks}}, \bibinfo {author} {\bibfnamefont {C.~M.}\ \bibnamefont {Bender}},\
  and\ \bibinfo {author} {\bibfnamefont {T.~T.}\ \bibnamefont {Wu}},\
  }\bibfield  {title} {\bibinfo {title} {Coupled anharmonic oscillators. {I}.
  {E}qual-mass case},\ }\href {https://doi.org/10.1103/PhysRevD.8.3346}
  {\bibfield  {journal} {\bibinfo  {journal} {Phys. Rev. D}\ }\textbf {\bibinfo
  {volume} {8}},\ \bibinfo {pages} {3346} (\bibinfo {year} {1973})}\BibitemShut
  {NoStop}%
\bibitem [{\citenamefont {Bon{\v c}a}\ \emph {et~al.}(2000)\citenamefont
  {Bon{\v c}a}, \citenamefont {Katra{\v s}nik},\ and\ \citenamefont
  {Trugman}}]{Bonca2000}%
  \BibitemOpen
  \bibfield  {author} {\bibinfo {author} {\bibfnamefont {J.}~\bibnamefont
  {Bon{\v c}a}}, \bibinfo {author} {\bibfnamefont {T.}~\bibnamefont {Katra{\v
  s}nik}},\ and\ \bibinfo {author} {\bibfnamefont {S.~A.}\ \bibnamefont
  {Trugman}},\ }\bibfield  {title} {\bibinfo {title} {Mobile bipolaron},\
  }\href {https://doi.org/10.1103/PhysRevLett.84.3153} {\bibfield  {journal}
  {\bibinfo  {journal} {Phys. Rev. Lett.}\ }\textbf {\bibinfo {volume} {84}},\
  \bibinfo {pages} {3153} (\bibinfo {year} {2000})},\ \Eprint
  {https://arxiv.org/abs/cond-mat/0001325} {arXiv:cond-mat/0001325}
  \BibitemShut {NoStop}%
\bibitem [{\citenamefont {Sous}\ \emph {et~al.}(2018)\citenamefont {Sous},
  \citenamefont {Chakraborty}, \citenamefont {Krems},\ and\ \citenamefont
  {Berciu}}]{Sous2018}%
  \BibitemOpen
  \bibfield  {author} {\bibinfo {author} {\bibfnamefont {J.}~\bibnamefont
  {Sous}}, \bibinfo {author} {\bibfnamefont {M.}~\bibnamefont {Chakraborty}},
  \bibinfo {author} {\bibfnamefont {R.~V.}\ \bibnamefont {Krems}},\ and\
  \bibinfo {author} {\bibfnamefont {M.}~\bibnamefont {Berciu}},\ }\bibfield
  {title} {\bibinfo {title} {Light bipolarons stabilized by {P}eierls
  electron-phonon coupling},\ }\href
  {https://doi.org/10.1103/PhysRevLett.121.247001} {\bibfield  {journal}
  {\bibinfo  {journal} {Phys. Rev. Lett.}\ }\textbf {\bibinfo {volume} {121}},\
  \bibinfo {pages} {247001} (\bibinfo {year} {2018})}\BibitemShut {NoStop}%
\bibitem [{\citenamefont {Zhang}\ \emph {et~al.}(2023)\citenamefont {Zhang},
  \citenamefont {Sous}, \citenamefont {Reichman}, \citenamefont {Berciu},
  \citenamefont {Millis}, \citenamefont {Prokof'ev},\ and\ \citenamefont
  {Svistunov}}]{ZhangPRX2023}%
  \BibitemOpen
  \bibfield  {author} {\bibinfo {author} {\bibfnamefont {C.}~\bibnamefont
  {Zhang}}, \bibinfo {author} {\bibfnamefont {J.}~\bibnamefont {Sous}},
  \bibinfo {author} {\bibfnamefont {D.~R.}\ \bibnamefont {Reichman}}, \bibinfo
  {author} {\bibfnamefont {M.}~\bibnamefont {Berciu}}, \bibinfo {author}
  {\bibfnamefont {A.~J.}\ \bibnamefont {Millis}}, \bibinfo {author}
  {\bibfnamefont {N.~V.}\ \bibnamefont {Prokof'ev}},\ and\ \bibinfo {author}
  {\bibfnamefont {B.~V.}\ \bibnamefont {Svistunov}},\ }\bibfield  {title}
  {\bibinfo {title} {Bipolaronic high-temperature superconductivity},\ }\href
  {https://doi.org/10.1103/PhysRevX.13.011010} {\bibfield  {journal} {\bibinfo
  {journal} {Phys. Rev. X}\ }\textbf {\bibinfo {volume} {13}},\ \bibinfo
  {pages} {011010} (\bibinfo {year} {2023})},\ \Eprint
  {https://arxiv.org/abs/2203.07380} {arXiv:2203.07380} \BibitemShut {NoStop}%
\bibitem [{\citenamefont {Balents}\ \emph {et~al.}(2002)\citenamefont
  {Balents}, \citenamefont {Fisher},\ and\ \citenamefont {Girvin}}]{BFG2002}%
  \BibitemOpen
  \bibfield  {author} {\bibinfo {author} {\bibfnamefont {L.}~\bibnamefont
  {Balents}}, \bibinfo {author} {\bibfnamefont {M.~P.~A.}\ \bibnamefont
  {Fisher}},\ and\ \bibinfo {author} {\bibfnamefont {S.~M.}\ \bibnamefont
  {Girvin}},\ }\bibfield  {title} {\bibinfo {title} {Fractionalization in an
  easy-axis {K}agome antiferromagnet},\ }\href
  {https://doi.org/10.1103/PhysRevB.65.224412} {\bibfield  {journal} {\bibinfo
  {journal} {Phys. Rev. B}\ }\textbf {\bibinfo {volume} {65}},\ \bibinfo
  {pages} {224412} (\bibinfo {year} {2002})}\BibitemShut {NoStop}%
\bibitem [{\citenamefont {Emery}\ and\ \citenamefont
  {Kivelson}(1993)}]{EmeryKivelson1993}%
  \BibitemOpen
  \bibfield  {author} {\bibinfo {author} {\bibfnamefont {V.~J.}\ \bibnamefont
  {Emery}}\ and\ \bibinfo {author} {\bibfnamefont {S.~A.}\ \bibnamefont
  {Kivelson}},\ }\bibfield  {title} {\bibinfo {title} {Frustrated electronic
  phase separation and high-temperature superconductors},\ }\href
  {https://doi.org/10.1016/0921-4534(93)90581-A} {\bibfield  {journal}
  {\bibinfo  {journal} {Physica C}\ }\textbf {\bibinfo {volume} {209}},\
  \bibinfo {pages} {597} (\bibinfo {year} {1993})}\BibitemShut {NoStop}%
\bibitem [{\citenamefont {J{\'o}nsson}\ \emph {et~al.}(1998)\citenamefont
  {J{\'o}nsson}, \citenamefont {Mills},\ and\ \citenamefont
  {Jacobsen}}]{JonssonMillsJacobsen1998}%
  \BibitemOpen
  \bibfield  {author} {\bibinfo {author} {\bibfnamefont {H.}~\bibnamefont
  {J{\'o}nsson}}, \bibinfo {author} {\bibfnamefont {G.}~\bibnamefont {Mills}},\
  and\ \bibinfo {author} {\bibfnamefont {K.~W.}\ \bibnamefont {Jacobsen}},\
  }\bibfield  {title} {\bibinfo {title} {Nudged elastic band method for finding
  minimum energy paths of transitions},\ }in\ \href
  {https://doi.org/10.1142/9789812839664_0016} {\emph {\bibinfo {booktitle}
  {Classical and Quantum Dynamics in Condensed Phase Simulations}}},\ \bibinfo
  {editor} {edited by\ \bibinfo {editor} {\bibfnamefont {B.~J.}\ \bibnamefont
  {Berne}}, \bibinfo {editor} {\bibfnamefont {G.}~\bibnamefont {Ciccotti}},\
  and\ \bibinfo {editor} {\bibfnamefont {D.~F.}\ \bibnamefont {Coker}}}\
  (\bibinfo  {publisher} {World Scientific},\ \bibinfo {address} {Singapore},\
  \bibinfo {year} {1998})\ pp.\ \bibinfo {pages} {385--404}\BibitemShut
  {NoStop}%
\bibitem [{\citenamefont {Henkelman}\ \emph {et~al.}(2000)\citenamefont
  {Henkelman}, \citenamefont {Uberuaga},\ and\ \citenamefont
  {J{\'o}nsson}}]{Henkelman2000}%
  \BibitemOpen
  \bibfield  {author} {\bibinfo {author} {\bibfnamefont {G.}~\bibnamefont
  {Henkelman}}, \bibinfo {author} {\bibfnamefont {B.~P.}\ \bibnamefont
  {Uberuaga}},\ and\ \bibinfo {author} {\bibfnamefont {H.}~\bibnamefont
  {J{\'o}nsson}},\ }\bibfield  {title} {\bibinfo {title} {A climbing image
  nudged elastic band method for finding saddle points and minimum energy
  paths},\ }\href {https://doi.org/10.1063/1.1329672} {\bibfield  {journal}
  {\bibinfo  {journal} {J. Chem. Phys.}\ }\textbf {\bibinfo {volume} {113}},\
  \bibinfo {pages} {9901} (\bibinfo {year} {2000})}\BibitemShut {NoStop}%
\bibitem [{\citenamefont {Wang}\ and\ \citenamefont
  {Chubukov}(2013)}]{WangChubukov2013}%
  \BibitemOpen
  \bibfield  {author} {\bibinfo {author} {\bibfnamefont {Y.}~\bibnamefont
  {Wang}}\ and\ \bibinfo {author} {\bibfnamefont {A.}~\bibnamefont
  {Chubukov}},\ }\bibfield  {title} {\bibinfo {title} {Quantum-critical pairing
  in electron-doped cuprates},\ }\href
  {https://doi.org/10.1103/PhysRevB.88.024516} {\bibfield  {journal} {\bibinfo
  {journal} {Phys. Rev. B}\ }\textbf {\bibinfo {volume} {88}},\ \bibinfo
  {pages} {024516} (\bibinfo {year} {2013})}\BibitemShut {NoStop}%
\bibitem [{\citenamefont {Marsiglio}(2018)}]{Marsiglio2018}%
  \BibitemOpen
  \bibfield  {author} {\bibinfo {author} {\bibfnamefont {F.}~\bibnamefont
  {Marsiglio}},\ }\bibfield  {title} {\bibinfo {title} {Eliashberg theory in
  the weak-coupling limit},\ }\href
  {https://doi.org/10.1103/PhysRevB.98.024523} {\bibfield  {journal} {\bibinfo
  {journal} {Phys. Rev. B}\ }\textbf {\bibinfo {volume} {98}},\ \bibinfo
  {pages} {024523} (\bibinfo {year} {2018})}\BibitemShut {NoStop}%
\end{thebibliography}
\end{document}